%% file: M-ary_Variance_Pattern_Noise_Modulation_Detection_Error_Analysis_and_Codebook_Design.tex
\documentclass[letterpaper,journal]{IEEEtran}
\input{preamble}
\hypersetup{
  pdftitle={M-ary Variance Pattern Noise Modulation: Detection, Error Analysis, and Codebook Design},
  pdfauthor={Shiqi Cui, Guangyao Liu, Yuanshuo Gang, Tianqi Mao, Ertugrul Basar, H\"useyin Arslan},
  pdfsubject={English M-VPNM manuscript draft},
  pdfkeywords={Bhattacharyya bound, diversity order, maximum-likelihood detection, noise modulation, variance codebooks}
}
\begin{document}
\bstctlcite{IEEEexample:BSTcontrol}
\title{\fontsize{24pt}{28pt}\selectfont $M$-ary Variance Pattern Noise Modulation: Detection, Error Analysis, and Codebook Design}
\author{Shiqi~Cui,
Guangyao~Liu,~\IEEEmembership{Member,~IEEE,}
Yuanshuo~Gang,
Tianqi~Mao,~\IEEEmembership{Member,~IEEE}, \\
Ertugrul Basar,~\IEEEmembership{Fellow,~IEEE},
and~H\"useyin~Arslan,~\IEEEmembership{Fellow,~IEEE}%
\thanks{This work was supported in part by the Beijing Nova Program under Grant number 202604841146 and the National Natural Science Foundation of China under Grant 62401054 and by the Scientific and Technological Research Council of Türkiye (TUBITAK) under Project 124E146. 
}%
\thanks{S. Cui, G. Liu, Y. Gang, and T. Mao are with the State Key Laboratory of Environment Characteristics and Effects for Near-space, Beijing Institute of Technology, Beijing 100081, China (e-mail: \{cuisqqq, liu\_gy, gangys, maotq\}@bit.edu.cn).}%
\thanks{Ertugrul Basar is with the Tampere Wireless Research Center, Department of Electrical Engineering, Tampere University, 33720 Tampere, Finland (e-mail: ertugrul.basar@tuni.fi).}%
\thanks{H\"useyin Arslan is with the Department of Electrical and Electronics Engineering, Istanbul Medipol University, Istanbul 34810, T\"urkiye (e-mail: huseyinarslan@medipol.edu.tr).}}
\markboth{IEEE Transactions on Communications,~Vol.~XX, No.~X, 2026}{Cui \textit{et al.}, Detection, Error Analysis, and Codebook Design for $M$-VPNM}
\IEEEaftertitletext{\vspace{-0\baselineskip}}
\maketitle
\input{frontmatter/abstract}
\input{sections/01_introduction_v2}

\input{sections/02_system_model}

\input{sections/03_detection_performance}
\input{sections/04_codebook_design}
\input{sections/05_numerical_results}

\input{sections/06_conclusion}


\bibliographystyle{IEEEtran}
\bibliography{references}
\end{document}

%% file: preamble.tex
\usepackage{amsmath,amsfonts,amssymb}
\AtBeginDocument{%
  \setlength{\abovedisplayskip}{3pt plus 1pt minus 1pt}%
  \setlength{\belowdisplayskip}{3pt plus 1pt minus 1pt}%
  \setlength{\abovedisplayshortskip}{0pt plus 1pt}%
  \setlength{\belowdisplayshortskip}{4pt plus 1pt minus 1pt}%
}
\usepackage{array}
\usepackage{textcomp}
\usepackage{stfloats}
\usepackage{url}
\usepackage{verbatim}
\usepackage{graphicx}
\usepackage{balance}
\usepackage{bm}
\usepackage{cite}
\usepackage{xr-hyper}
\usepackage[pdfencoding=auto,bookmarks=true,bookmarksnumbered=true,bookmarksopen=true,bookmarksopenlevel=1]{hyperref}
\hypersetup{
  colorlinks=true,
  linkcolor=blue,
  filecolor=magenta,
  urlcolor=cyan,
  breaklinks=true,
  pdfpagemode=UseOutlines,
  pdfstartview=FitH,
  pdfdisplaydoctitle=true
}
\usepackage{xurl}
\graphicspath{{figures/}}
\newtheorem{theorem}{Theorem}
\newtheorem{proposition}[theorem]{Proposition}
\newtheorem{corollary}{Corollary}
\newtheorem{lemma}{Lemma}
\renewcommand{\IEEEproofindentspace}{\parindent}
\newenvironment{proof}{\IEEEproof}{\endIEEEproof}
\usepackage[ruled,vlined,linesnumbered]{algorithm2e}
\SetAlgoCaptionSeparator{:}
\DontPrintSemicolon

\SetCommentSty{algstagefont}
\SetKwComment{StageComment}{}{}
\SetKwInput{KwIn}{Input}
\SetKwInput{KwOut}{Output}
\usepackage[caption=false,font=footnotesize]{subfig}

\usepackage[dvipsnames]{xcolor}

%% file: frontmatter/abstract.tex
\begin{abstract}
Noise modulation with a fixed alphabet of strictly positive variances exhibits an error floor for any finite sample budget. To address this issue, we propose $M$-ary variance pattern noise modulation ($M$-VPNM), which jointly designs slot activation patterns and positive variance levels for complex Gaussian noise.
Assuming known instantaneous channel power gains, we derive the joint maximum-likelihood energy detector. Exact integrals for all symbol transition probabilities yield the symbol error probability (SEP) and bit error probability (BEP).
For a fixed normalized codebook and fixed sample counts, the SEP vanishes as the signal-to-noise ratio (SNR) tends to infinity if and only if all codewords have distinct activation patterns.
Under independent Rician fading with a fixed finite Rician factor, two complex samples per distinguishing slot suffice for the codebook diversity order to equal the minimum Hamming distance between activation patterns.
At finite SNR, we combine repetition-aided initialization with projected gradient refinement to reduce a Hamming-weighted Bhattacharyya bound on the BEP under average power and peak variance constraints.
Simulations validate the theoretical
analysis and demonstrate improved bit error rate (BER) performance over the considered baseline schemes across additive white Gaussian noise, Rayleigh, and Rician channels.
\end{abstract}

\vspace{-4mm}

%% file: sections/01_introduction_v2.tex
\section{Introduction}\label{sec:introduction}

\IEEEPARstart{S}{ixth-generation} (6G) networks are expected to support massive machine-type communications (mMTC) and widespread Internet of Things (IoT) deployments, creating a demand for signaling methods with low energy consumption and simple transmitter hardware~\cite{Song2026DynamicAmbientIoT,Famaey2026AmbientIoTSurvey,Gu2025BackscatterSurvey}.
A promising approach to meeting these requirements is noise modulation, which uses random waveforms as carriers and encodes information in their statistical properties~\cite{Basar2023Thermal,Basar2024KirchhoffJohnson,daSilva2026SurveyNoise,Basar2024Noise}.
Owing to its potential to reduce power consumption and hardware complexity, noise modulation was widely studied for IoT applications~\cite{Naser2023ZeroEnergy6G,Shen2025Channel,Alshawaqfeh2026Mary,dosAnjos2026Differential,paperd52f5a1dfae9}, covert communication~\cite{paper09bdbf3687ef, Ma2026ThermalPrototype} and uplink and downlink transmissions~\cite{Yang2026Uplink,Li2026Downlink}.

\subsection{Related Work}
Existing studies have exploited various statistical features, including the variance, mean, and kurtosis, among which variance-based schemes were widely investigated and straightforward to implement~\cite{Basar2023Thermal, Basar2024Noise, Altun2026Quadrature, Zayyani2026Generalized, Zayyani2026Composite}.
In variance-based noise modulation, symbols are detected from the energies of random waveforms whose variances carry the information. With finitely many samples, fluctuations in the transmitted energy can make different variance levels difficult to distinguish even at a high signal-to-noise ratio (SNR). This raises the question of how to choose the variance levels and arrange active and silent intervals to improve symbol distinguishability under fixed sample and average power budgets.

Within this class of schemes, both scalar variance alphabets and temporal signaling structures were developed.
Noise modulation with thermal and externally generated noise waveforms was developed in~\cite{Basar2024Noise}, together with a scheme that swapped high and low variances between two half-symbol intervals and a time diversity scheme that distributed samples of the same bit across independently faded intervals. For binary thermal noise modulation (TNM), the analysis in~\cite{Alshawaqfeh2024Thermal} derived the maximum-likelihood (ML) energy threshold and the exact bit error probability (BEP) under a nonfading model, together with a high-SNR error floor for a fixed positive variance ratio. The $M$-ary TNM ($M$-TNM) extension in~\cite{Alshawaqfeh2026Mary} derived adjacent decision thresholds and the exact symbol error probability (SEP), and the scalar variance constellation was then optimized under practical constraints.
The aforementioned schemes established variance signaling and energy detection over scalar alphabets, with codewords distinguished solely by their variance levels.

Allowing silence by setting the transmit variance to zero in selected intervals introduced temporal activation patterns as a further signaling dimension. On-off digital noise modulation (OODN), proposed in~\cite{dosAnjos2025OnOff}, used silence and synthesized complex Gaussian noise as the two binary states. Its likelihood ratio thresholds were derived from sample energies with Gamma distributions in~\cite{dosAnjos2026OnOff}, along with exact bit error probabilities in additive white Gaussian noise (AWGN) and \(\alpha\)--\(\mu\) fading. The authors of~\cite{dosAnjos2026MultiBit} further developed multi-bit OODN ($M$-OODN), which partitioned each symbol into binary subsymbols and used all activation combinations. Over an AWGN channel, the full Cartesian alphabet and factored likelihood reduced joint ML detection to independent binary energy tests. In~\cite{Bilgin2026Ternary}, ternary noise modulation combined silence with low and high variances over two consecutive blocks to form eight signaling states. For synchronous multiuser operation, the authors of~\cite{Araujo2026MultiUser} derived detection thresholds and characterized the error floor caused by interference in the OODN scheme. These schemes demonstrated how active levels and their temporal arrangement carried information, with detection rules tailored to their alphabets and channel models. Nevertheless, due to the limited degrees of freedom (DoF) in selecting the positive variance levels across slots and codewords, such methods still leave considerable room for improvement in error performance.


\subsection{Motivation and Contributions}
The preceding schemes separately addressed the design of variance levels and temporal activation patterns, relying on predefined alphabet structures~\cite{Alshawaqfeh2026Mary,dosAnjos2026MultiBit}.
This motivates jointly designing the activation patterns and positive variance levels of a general temporal codebook.
Since both the variance levels and their temporal arrangement affect the overlap of the received energy distributions, this joint design provides additional DoF to improve symbol distinguishability under fading.
However, exploiting this flexibility requires moving beyond the structured alphabets that simplify existing detection and performance analyses.
For general variance codebooks, three difficulties arise in detection, asymptotic analysis, and design:
1) Non-Cartesian alphabets require joint detection, and the resulting multidimensional decision regions complicate exact error analysis.
2) The coupled effects of codeword supports, sample counts, and fading statistics complicate the characterization of error floors and diversity orders.
3) Directly optimizing the exact BEP is computationally expensive because each codebook update requires recomputing decision integrals and channel averages.

To address these challenges, we propose a novel noise modulation scheme, termed $M$-ary variance pattern noise modulation ($M$-VPNM).
In this scheme, each of \(M\) equiprobable symbols is assigned a nonnegative \(L\)-dimensional variance vector, with one entry per slot.
The transmitted samples are zero-mean circularly symmetric complex Gaussian, and the support of a codeword is its set of slots with positive transmit variance. 
As illustrated in Fig.~\ref{fig:signal-model-comparison}, scalar variance alphabets and on-off activation patterns are special cases of this model. 
NoiseMod~\cite{Basar2024Noise} and $M$-TNM~\cite{Alshawaqfeh2026Mary} used one positive variance level per symbol, whereas OODN~\cite{dosAnjos2025OnOff} and $M$-OODN~\cite{dosAnjos2026MultiBit} used silence and a fixed active variance. 
The proposed $M$-VPNM generalizes these structures by allowing both the active slots and the positive variance levels within each codeword to be jointly designed to improve the distinguishability of the received energy distributions.  This joint design offers additional DoF to exploit temporal diversity and improve detection reliability. Furthermore, we develop the corresponding optimal detector and demonstrate through simulations that the proposed $M$-VPNM scheme achieves better error performance than the considered baseline schemes.

The main contributions are summarized as follows:
\begin{figure}[!t]
\centering
\includegraphics[width=\columnwidth]{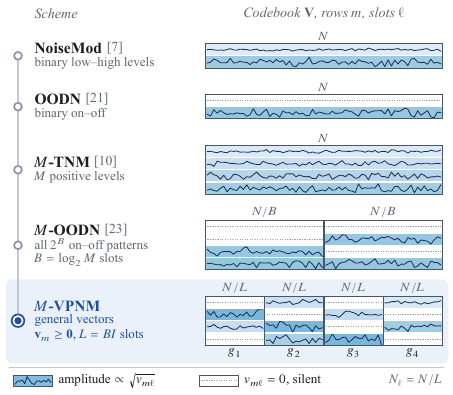}
\caption{Variance codebook structures of noise modulation schemes with slots of equal length. Waveform traces indicate active slots, and dotted lines denote silent periods. In both slotted panels, \(B=\log_2M\) is the number of bits per symbol. $M$-OODN uses \(B\) subsymbols, and $M$-VPNM uses \(L=BI\) slots with \(I\in\mathbb Z_{\ge1}\) slots per bit.}
\label{fig:signal-model-comparison}
\vspace{-4mm}
\end{figure}


\begin{itemize}
\item We derive the joint ML detector based on slot energies for general variance vector codebooks, along with exact integral expressions for the complete transition probability matrix, SEP, and BEP of this detector. We also establish a Bhattacharyya (BH) upper bound weighted by Hamming distances for codebook design at finite SNR.
\item For a fixed normalized codebook with finite sample counts, we prove that the high-SNR SEP vanishes if and only if all codeword supports are distinct. For independent fading power gains with power-law lower tails, we characterize the exact pairwise diversity order and show that the weakest pair determines codebook diversity. In particular, under Rician fading with a finite Rician factor, at least two complex samples per distinguishing slot suffice for the pairwise diversity order to equal the number of differing support positions.
\item We develop a two-stage codebook design using the BH objective, combining repetition-aided initialization with multi-start projected gradient optimization.
For ideal iterations with a fixed finite quadrature rule, we prove that the objective values converge monotonically and every accumulation point is first-order stationary. Simulation results show bit error rate (BER) improvements over the baseline schemes in the considered AWGN and flat fading channels.
\end{itemize}
\subsection{Organization and Notation}
The remainder of this paper is organized as follows. Section~\ref{sec:system} presents the system model. Section~\ref{sec:performance} develops the detector and performance analysis, and Section~\ref{sec:design} describes the codebook design. Section~\ref{sec:results} presents the numerical validation and codebook comparisons, and Section~\ref{sec:conclusion} concludes the paper.

\textit{Notation:} Boldface lowercase and uppercase letters denote vectors and matrices, \((\cdot)^{\mathsf T}\) denotes transpose, and \(\mathbf1_n\) is the all-ones vector of length \(n\).
The Frobenius inner product is \(\langle\mathbf X,\mathbf Y\rangle_F=\sum_{m,\ell}x_{m\ell}y_{m\ell}\), and \(\|\mathbf X\|_{\max}\) is the largest absolute entry of \(\mathbf X\).
\([x]_a^c=\min(c,\max(a,x))\) clips \(x\) to \([a,c]\).
\(|\cdot|\) and \(\triangle\) denote set cardinality and symmetric difference.
\(\Pr(\cdot)\), \(\mathbb E[\cdot]\), and \(\mathbb I\{\cdot\}\) denote probability, expectation, and the indicator function.
\(\mathcal{CN}(0,\sigma^2)\) denotes a zero-mean circularly symmetric complex Gaussian distribution with variance \(\sigma^2\).
Logarithms are natural, and \(d_H(\cdot,\cdot)\) denotes Hamming distance.

%% file: sections/02_system_model.tex
\section{System Model}\label{sec:system}

\begin{figure*}[!t]
\centering
\includegraphics[width=\textwidth]{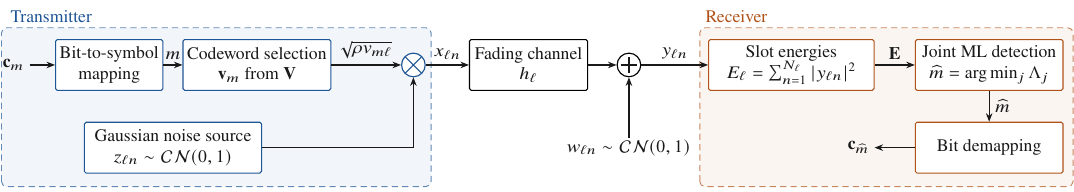}
\caption{Block diagram of the $M$-VPNM system.}
\label{fig:system-model}
\vspace{-4mm}
\end{figure*}

Consider a frame of \(N\) independent complex samples divided into \(L\) slots, where slot \(\ell\) contains \(N_\ell\in\mathbb Z_{\ge1}\) samples and \(N=\sum_{\ell=1}^LN_\ell\). As illustrated in Fig.~\ref{fig:system-model}, the $M$-VPNM transmitter maps \(B=\log_2M\) information bits \(\mathbf c_m\in\{0,1\}^B\) to one of \(M=2^B\) equiprobable symbols, where \(m\in\{1,\ldots,M\}\), and each symbol is represented by a nonnegative variance codeword. For each of the \(L\) slots, the codeword specifies the variance of the independent zero-mean complex Gaussian samples transmitted over the fading channel. The receiver computes the slot energies and jointly detects the transmitted symbol and its bit label using an ML energy detector. 
The levels of all symbols form the variance codebook \(\mathbf V=[v_{m\ell}]\in\mathbb R_{\ge0}^{M\times L}\), which is normalized by the average power constraint
\begin{equation}
\frac1{MN}\sum_{m=1}^M\sum_{\ell=1}^L N_\ell v_{m\ell}=1,
\label{eq:2}
\end{equation}
where \(v_{m\ell}\ge0\) is the normalized variance level of symbol \(m\) in slot \(\ell\). Row \(m\) of \(\mathbf V\), \(\mathbf v_m^{\mathsf T}=(v_{m1},\ldots,v_{mL})\), is the variance codeword associated with the bit label \(\mathbf c_m\).
Fig.~\ref{fig:signal-model-comparison} shows an example of $M$-VPNM with \(M=L=4\) and \(B=2\). The first codeword activates only slots 2 and 4, with \(v_{12}=2v_{14}\).

When symbol \(m\) is transmitted, the $n$-th transmitted sample of slot \(\ell\) can be expressed as
\begin{equation}
x_{\ell n}=\sqrt{\rho v_{m\ell}}\,z_{\ell n},
\label{eq:tx}
\end{equation}
where \(\rho\) denotes the average transmit SNR, and \(z_{\ell n}\sim\mathcal{CN}(0,1)\) is the unit-power random waveform sample generated by the transmitter. According to~\eqref{eq:2} and~\eqref{eq:tx}, the average transmitted energy per frame is \(N\rho\), and the average transmitted power per sample is \(\rho\). The corresponding received samples are
\begin{equation}
y_{\ell n}=h_\ell x_{\ell n}+w_{\ell n},
\label{eq:1}
\end{equation}
where \(h_\ell\) is the channel coefficient which remains constant throughout slot \(\ell\), and \(w_{\ell n}\sim\mathcal{CN}(0,1)\) is the AWGN sample.
The transmitted and received samples are normalized by \(\sqrt{N_0}\), yielding unit noise variance and \(\rho=P_{\mathrm{avg}}/N_0\), where \(P_{\mathrm{avg}}\) and \(N_0>0\) are the average transmit power and noise power per complex sample before normalization, respectively.
All waveform and noise samples are independent of the channel coefficients. The normalized Rician channel is modeled as
\begin{equation}
h_\ell=\sqrt{\frac{K}{K+1}}\,e^{\mathrm j\phi_\ell}+\sqrt{\frac1{K+1}}\,\tilde h_\ell,
\label{eq:3}
\end{equation}
where \(0\le K<\infty\) is the linear Rician factor, \(\phi_\ell\in\mathbb R\) is the deterministic line-of-sight phase, and \(\tilde h_\ell\sim\mathcal{CN}(0,1)\) is \!the scattered \!component. \!The power gain \(g_\ell=|h_\ell|^2\) satisfies \(\mathbb E[g_\ell]=1\). The scattered components \(\{\tilde h_1,\ldots,\tilde h_L\}\) are mutually independent, so the gains are independent across slots.

For detection, the receiver is assumed to know the instantaneous power gain vector \(\mathbf g=(g_1,\ldots,g_L)^{\mathsf T}\in\mathbb R_{\ge0}^L\), the receiver noise power, the codebook, and the sample allocation. Circular symmetry of the transmitted samples makes the conditional likelihood depend on $h_\ell$ only through $g_\ell$, so channel phase knowledge is unnecessary~\cite{Shen2025Channel}. The transmitter designs the codebook for a specified operating SNR and channel distribution, then keeps it fixed across channel realizations at that design point. The receiver computes the slot energies, jointly detects the transmitted symbol and recovers its bit label.

%% file: sections/03_detection_performance.tex
\section{Detection and Performance Analysis}\label{sec:performance}

In this section, we derive the joint ML detector and obtain exact integral expressions and BH upper bounds for its SEP and BEP. We then characterize the high-SNR error floor and the pairwise and codebook diversity orders.
\vspace{-4mm}
\subsection{Optimal Detection}\label{optimal-detection}

Conditional on the transmitted symbol \(m\) and the gain vector \(\mathbf g\), the receiver observes \(L\) mutually independent slot energies distributed as
\begin{equation}
E_\ell\mid(m,\mathbf g)\sim\operatorname{Gamma}(N_\ell,q_{m\ell}),\quad\ell=1,\ldots,L,
\label{eq:4}
\end{equation}
where \(E_\ell=\sum_{n=1}^{N_\ell}|y_{\ell n}|^2\) is the energy of slot \(\ell\), \(\operatorname{Gamma}(a,\theta)\) denotes the Gamma distribution with shape parameter \(a\) and scale parameter \(\theta\), and the received variance of slot \(\ell\) under symbol \(m\) is given by
\begin{equation}
q_{m\ell}=1+\rho g_\ell v_{m\ell}\ge1.
\label{eq:q}
\end{equation}
Since the squared sample magnitudes within each slot are conditionally independent and exponentially distributed with mean \(q_{m\ell}\), \(E_\ell\) has conditional mean \(N_\ell q_{m\ell}\) and conditional variance \(N_\ell q_{m\ell}^2\).

The conditional joint density of the slot energy vector \(\mathbf E=(E_1,\ldots,E_L)^{\mathsf T}\in\mathbb R_{\ge0}^L\) is
\begin{equation}
f_m(\mathbf e\mid\mathbf g)
=\prod_{\ell=1}^L
\frac{e_\ell^{N_\ell-1}\exp(-e_\ell/q_{m\ell})}
{\Gamma(N_\ell)\,q_{m\ell}^{N_\ell}},
\label{eq:5}
\end{equation}
where \(\mathbf e=(e_1,\ldots,e_L)^{\mathsf T}\in\mathbb R_{>0}^L\) is a realization of \(\mathbf E\) and \(\Gamma(\cdot)\) is the Gamma function. For fixed $\mathbf g$, the likelihood of the received samples depends on \(m\) only through \(\prod_\ell q_{m\ell}^{-N_\ell}\exp(-E_\ell/q_{m\ell})\). Thus, $\mathbf E$ is a sufficient statistic for symbol detection. Given \(\mathbf E\) and \(\mathbf g\), the sample phases and the allocation of energy among samples within each slot provide no additional information about the transmitted symbol. Under equal symbol priors, the optimal decision maximizes \(f_j(\mathbf E\mid\mathbf g)\) over \(j\). Taking the negative logarithm of~\eqref{eq:5} and discarding the terms independent of \(j\) gives
\begin{equation}
\widehat m=\arg\min_{1\le j\le M}\Lambda_j(\mathbf E,\mathbf g),
\label{eq:6}
\end{equation}
where \(\widehat m\) is the detected symbol and the decision metric for candidate \(j\) is given by
\begin{equation}
\Lambda_j(\mathbf E,\mathbf g)
=\sum_{\ell=1}^L\left[N_\ell\log q_{j\ell}+\frac{E_\ell}{q_{j\ell}}\right].
\label{eq:score}
\end{equation}
With known \(\mathbf g\) and equal priors, this rule minimizes the SEP under zero-one symbol loss. 

\begin{figure}[!t]
\centering
\includegraphics[width=\columnwidth]{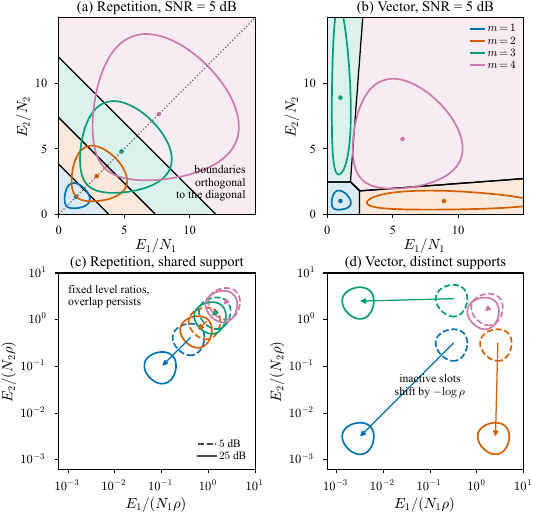}
\caption{ML detection geometry in AWGN with \(N_1=N_2=8\). Repetition levels are \(\{0.1,0.6,1.2,2.1\}\), and vector codewords are \(\{(0,0),(2.5,0),(0,2.5),(1.5,1.5)\}\). (a), (b) ML regions at \(5\) dB SNR. (c), (d) Normalized energy contours at \(5\) dB (dashed) and \(25\) dB (solid). Each contour encloses \(90\%\) of its codeword's conditional probability mass.}
\label{fig:energy-geometry}
\vspace{-4mm}
\end{figure}

The ML decision region for candidate $j$ is defined as
\begin{equation}
\begin{aligned}
\mathcal R_j(\mathbf g)=\{\mathbf e\ge\mathbf0\mid
&\ \Lambda_j(\mathbf e,\mathbf g)<\Lambda_k(\mathbf e,\mathbf g),\ 1\le k<j,\\
&\ \Lambda_j(\mathbf e,\mathbf g)\le\Lambda_k(\mathbf e,\mathbf g),\ j<k\le M\}.
\end{aligned}
\label{eq:7}
\end{equation}
The strict inequalities select the smallest index among candidates attaining the minimum metric. For fixed \(\mathbf g\), ties occur with zero probability when the candidates have pairwise distinct received variance vectors. Candidates with identical received variance vectors, as with repeated codewords, have identical metrics, and the same rule resolves any tie at the minimum. Each metric difference is affine in the slot energies, so a region is the intersection of the nonnegative orthant and finitely many half-spaces. For a repetition codebook in AWGN, as in binary TNM~\cite{Alshawaqfeh2024Thermal} and $M$-TNM~\cite{Alshawaqfeh2026Mary}, the total energy is a sufficient statistic, and the decision regions are intervals in the total energy separated by adjacent thresholds. In contrast, a general vector codebook requires the joint comparison of all \(M\) metrics using the full energy vector. Fig.~\ref{fig:energy-geometry} compares the geometry in energy space of a repetition codebook and a vector codebook for \(M=4\) and \(L=2\) in AWGN. 
As shown in Fig.~\ref{fig:energy-geometry}(a) and Fig.~\ref{fig:energy-geometry}(b), the decision boundaries of the repetition codebook are orthogonal to the diagonal, whereas the general vector codebook partitions the energy plane into distinct polyhedral regions.

\subsection{Transition Probabilities and Bhattacharyya Bounds}\label{transition-probabilities-and-bhattacharyya-bounds}

For a fixed channel power gain vector \(\mathbf g\), the conditional transition probabilities of deciding \(j\) when \(m\) was transmitted are given by
\begin{equation}
C_{mj}(\mathbf g)
=\int_{\mathcal R_j(\mathbf g)}f_m(\mathbf e\mid\mathbf g)\,\mathrm d\mathbf e.
\label{eq:8}
\end{equation}
Correspondingly, \(\overline C_{mj}=\mathbb E_{\mathbf g}[C_{mj}(\mathbf g)]\) is its average over the channel. 
The decision regions partition the nonnegative energy space, so every row of the transition matrices \(\mathbf C(\mathbf g),\overline{\mathbf C}\in[0,1]^{M\times M}\) sums to one.
For equiprobable symbols, the average SEP and BEP after ML detection follow from the averaged transition probabilities as
\begin{equation}
\overline P_s=1-\frac1M\sum_{m=1}^M\overline C_{mm},
\label{eq:ser}
\end{equation}
\begin{equation}
\overline P_b=\frac1{MB}\sum_{m=1}^M\sum_{j=1}^M H_{mj}\overline C_{mj},
\label{eq:9}
\end{equation}
where \(H_{mj}=d_H(\mathbf c_m,\mathbf c_j)\in\{0,\ldots,B\}\) denotes the Hamming distance between the fixed bit labels of symbols \(m\) and \(j\). Since \(H_{mm}=0\) and distinct bit labels satisfy \(1\le H_{mj}\le B\) for \(m\ne j\), it follows that \(\overline P_s/B\le\overline P_b\le\overline P_s\).


For \(M>2\), deciding in favor of symbol \(j\) requires \(\Lambda_j\) to be no larger than any other candidate metric. For fixed \(\mathbf g\), this gives \(C_{mj}(\mathbf g)\le\Pr\{\Lambda_j\le\Lambda_m\mid m,\mathbf g\}\) for \(j\ne m\). Pairwise comparisons therefore provide tractable upper bounds on the transition probabilities. For \(1\le i<j\le M\), the pairwise overlap between the conditional densities is defined as
\begin{equation}
O_{ij}(\mathbf g)
=\int_{\mathbb R_{\ge0}^L}\min\{f_i(\mathbf e\mid\mathbf g),f_j(\mathbf e\mid\mathbf g)\}\,\mathrm d\mathbf e,
\label{eq:11}
\end{equation}
where \(O_{ij}(\mathbf g)\in(0,1]\) is the pairwise overlap. For a binary problem comprising only hypotheses \(i\) and \(j\) with equal priors, the optimal error probability is \(O_{ij}/2\). We use these overlaps to derive SEP and BEP bounds for the \(M\)-ary detector.

Replacing the minimum in~\eqref{eq:11} by a geometric mean gives the conditional BH coefficient. Conditional independence across slots under each hypothesis gives
\begin{equation}
\beta_{ij}(\mathbf g)
=\int\sqrt{f_i(\mathbf e\mid\mathbf g)f_j(\mathbf e\mid\mathbf g)}\,\mathrm d\mathbf e
=\prod_{\ell=1}^LB_{ij\ell}(g_\ell),
\label{eq:12}
\end{equation}
where \(B_{ij\ell}(g_\ell)\) is the BH factor of slot \(\ell\). In each slot, the geometric mean of the two densities has a Gamma kernel with exponential rate \((1/q_{i\ell}+1/q_{j\ell})/2\). Evaluating this Gamma integral gives
\begin{equation}
B_{ij\ell}(g_\ell)=\left(\frac{2\sqrt{q_{i\ell}q_{j\ell}}}{q_{i\ell}+q_{j\ell}}\right)^{N_\ell},
\label{eq:slotBH}
\end{equation}
which depends on \(\mathbf g\) only through \(g_\ell\). The conditional BH coefficient \(\beta_{ij}(\mathbf g)\) equals one if and only if the received variance vectors are identical. Any slot with unequal scales contributes a factor strictly below one.

For the joint ML detector, the two directed transition probabilities satisfy
\begin{equation}
C_{ij}(\mathbf g)+C_{ji}(\mathbf g)
\le O_{ij}(\mathbf g)\le\beta_{ij}(\mathbf g).
\label{eq:pairbound}
\end{equation}
The first inequality follows from the ML decision regions. On \(\mathcal R_j\), \(f_j\ge f_i\), so the smaller density is \(f_i\). On \(\mathcal R_i\), it is \(f_j\). These regions are disjoint, and the sum of their overlap integrals cannot exceed the integral over the entire space. The second inequality follows pointwise from \(\min(a,c)\le\sqrt{ac}\). Averaging~\eqref{eq:pairbound} over \(\mathbf g\) and using \(H_{ij}=H_{ji}\) to group the directed terms in~\eqref{eq:9} into unordered pairs yields the BH upper bound weighted by Hamming distances:
\begin{equation}
\overline P_b\le\frac1{MB}\sum_{i<j}H_{ij}\overline\beta_{ij},
\label{eq:13}
\end{equation}
where \(\overline\beta_{ij}=\mathbb E_{\mathbf g}[\beta_{ij}(\mathbf g)]\) is the average BH coefficient. Replacing \(H_{ij}/(MB)\) by \(1/M\) gives the corresponding SEP upper bound. Since the channel power gains \(\{g_1,\ldots,g_L\}\) are mutually independent, averaging~\eqref{eq:12} gives
\begin{equation}
\overline\beta_{ij}=
\prod_{\ell=1}^L\mathbb E_{g_\ell}[B_{ij\ell}(g_\ell)].
\label{eq:14}
\end{equation}
This factorization reduces the evaluation of each average BH coefficient to \(L\) one-dimensional channel integrals. The resulting BH bound provides a smooth objective for codebook design in Section~\ref{sec:design}, without requiring integration over the complete ML decision regions.

\subsection{Error Floors and Codeword Supports}\label{support-dependent-error-floors}

Next, we investigate how the codeword supports determine whether a fixed codebook exhibits a positive error floor in the high-SNR regime. Let \(\mathcal S_m=\{\ell\in\{1,\ldots,L\}\mid v_{m\ell}>0\}\) denote the support of codeword \(m\), i.e., its set of active slots, and let \(\mathcal G_{\mathcal S}=\{m\in\{1,\ldots,M\}\mid\mathcal S_m=\mathcal S\}\) denote the index set of codewords sharing support \(\mathcal S\). Throughout this subsection, \(M,L,\{N_1,\ldots,N_L\}\), the normalized codebook \(\mathbf V\), and the gain distribution remain fixed as \(\rho\to\infty\). Variance levels may be exactly zero. The receiver knows the instantaneous gains, which satisfy \(g_\ell>0\) almost surely for \(\ell=1,\ldots,L\).

\begin{theorem}[Error floor of a fixed codebook]\label{thm:1}
Under these assumptions, the average SEP under ML detection converges as \(\rho\to\infty\) to
\begin{equation}
P_{s,\infty}\!=\!1\!-\!\frac1M\!
\sum_{\substack{\mathcal S\\\mathcal G_{\mathcal S}\ne\varnothing}}\,
\int\limits_{\mathbb R_{>0}^{|\mathcal S|}}\!
\max_{m\in\mathcal G_{\mathcal S}}\!
\prod_{\ell\in\mathcal S}\!
\frac{\widetilde e_\ell^{N_\ell-1}e^{-\widetilde e_\ell/v_{m\ell}}}
{\Gamma(N_\ell)v_{m\ell}^{N_\ell}}
\,\mathrm d\widetilde{\mathbf e}_{\mathcal S},
\label{eq:16}
\end{equation}
where \(\widetilde{\mathbf e}_{\mathcal S}\!\!=\!\!(\widetilde e_\ell)_{\ell\in\mathcal S}\!\!\in\!\!\mathbb R_{>0}^{|\mathcal S|}\) collects realizations of the normalized energies \(E_\ell/(\rho g_\ell)\) of the active slots. For the empty support, the empty product and the corresponding zero-dimensional integral equal one. Moreover, \(P_{s,\infty}=0\) if and only if the codeword supports \(\{\mathcal S_1,\ldots,\mathcal S_M\}\) are pairwise distinct.
\end{theorem}
\begin{proof}
See Appendix~\ref*{S-proof:error-floor} in~\cite{Cui2026SupplementaryProofs}.
\end{proof}

The result combines two limiting behaviors. Conditional on positive gains, normalizing the energies by \(\rho g_\ell\) drives the scale of an inactive slot to zero and that of an active slot to a fixed positive level, enabling support recovery at high SNR. When multiple codewords share a support, their limiting observation distributions overlap, yielding a positive error floor within that group. For a nonempty shared support, the limiting Gamma densities are strictly positive throughout the same orthant. Codewords sharing the empty support have identical observation distributions. Fig.~\ref{fig:energy-geometry}(c) and Fig.~\ref{fig:energy-geometry}(d) show both behaviors for the codebooks in Fig.~\ref{fig:energy-geometry}(a) and Fig.~\ref{fig:energy-geometry}(b). For the AWGN examples in these panels, the probability contours in the logarithmic coordinates \(\log_{10}[E_\ell/(N_\ell\rho)]\) translate without changing shape. The location parameter of an inactive coordinate decreases as \(-\log_{10}\rho\), whereas that of an active coordinate approaches \(\log_{10}v_{m\ell}\). The normalized energy distributions of the repetition codewords continue to overlap in the limit, whereas those of the vector codewords with distinct supports become asymptotically separable.
Since \(\overline P_s/B\le\overline P_b\le\overline P_s\), pairwise distinct supports are also necessary and sufficient for the BEP after ML detection to vanish. More precisely, \(P_{s,\infty}/B\le\liminf_{\rho\to\infty}\overline P_b\le\limsup_{\rho\to\infty}\overline P_b\le P_{s,\infty}\), so repeated supports keep the BEP bounded away from zero as \(\rho\to\infty\).

Since \(L\) slots admit at most \(2^L\) distinct supports, any fixed codebook with \(M>2^L\) has repeated supports and a strictly positive SEP floor. If every entry of every codeword is positive, all codewords belong to the group with full support and a floor is unavoidable. Repetition codebooks admit only the empty and full supports, so any fixed repetition design with at least three distinct codewords has repeated supports.

\subsection{Pairwise and Codebook Diversity}\label{pairwise-and-codebook-diversity}

The SEP diversity order is defined by
\begin{equation}
d_s=-\lim_{\rho\to\infty}\frac{\log\overline P_s(\rho)}{\log\rho},
\label{eq:17}
\end{equation}
and the BEP diversity order \(d_b\) is defined analogously using \(\overline P_b\). Both diversity orders are defined whenever the respective limits exist, with the normalized codebook and sample counts held fixed. The inequality \(\overline P_s/B\le\overline P_b\le\overline P_s\) implies that if either limit exists, the other also exists and both diversity orders are equal.

Since the ordering of the received variances for a pair \((i,j)\) may reverse across slots, we account for both ordering directions when bounding the overlap. Let \(t_\ell=\max(q_{i\ell},q_{j\ell})/\min(q_{i\ell},q_{j\ell})\ge1\) denote the received variance ratio in slot \(\ell\). We define \(\mathcal I_+=\{\ell\in\{1,\ldots,L\}\mid q_{j\ell}>q_{i\ell}\}\) and \(\mathcal I_-=\{\ell\in\{1,\ldots,L\}\mid q_{i\ell}>q_{j\ell}\}\) as the sets of slots in which the received variance is larger under hypotheses \(j\) and \(i\), respectively. The corresponding directional products and sample counts are defined as \(R_\pm=\prod_{\ell\in\mathcal I_\pm}t_\ell^{N_\ell}\) and \(n_\pm=\sum_{\ell\in\mathcal I_\pm}N_\ell\), respectively. Empty products equal one, and empty sums equal zero.

For the lower bound, let \(f_0\) denote the reference density obtained from~\eqref{eq:5} by replacing each received variance with the slotwise minimum \(\min(q_{i\ell},q_{j\ell})\). For \(\ell\in\mathcal I_+\), the slot factors of \(f_i\) and \(f_0\) coincide. The ratio of the slot factor of \(f_j\) to that of \(f_0\) is \(t_\ell^{-N_\ell}\exp[(1-t_\ell^{-1})e_\ell/q_{i\ell}]\ge t_\ell^{-N_\ell}\). The slots of \(\mathcal I_-\) behave symmetrically, so \(f_i\ge f_0/R_-\) and \(f_j\ge f_0/R_+\) pointwise. Hence, \(\min\{f_i,f_j\}\ge f_0/\max(R_+,R_-)\). For the upper bound, the pointwise inequality \(\min(a,c)\le a^{1-s}c^s\) with \(s\in(0,1)\) generalizes the geometric mean in~\eqref{eq:12}, and integrating it slot by slot gives \(O_{ij}\le\kappa_{ij}(s)\) with
\begin{equation}
\begin{aligned}
\kappa_{ij}(s)
&=\int f_i^{1-s}f_j^s\,\mathrm d\mathbf e\\
&=\prod_{\ell\in\mathcal I_+}\frac{t_\ell^{-sN_\ell}}{(1\!-\!s\!+\!s/t_\ell)^{N_\ell}}
\prod_{\ell\in\mathcal I_-}\frac{t_\ell^{-(1-s)N_\ell}}{(s\!+\!(1\!-\!s)/t_\ell)^{N_\ell}},
\end{aligned}
\label{eq:chernoff}
\end{equation}
where \(\kappa_{ij}(s)\) denotes the Chernoff affinity of the pair and satisfies \(\kappa_{ij}(1/2)=\beta_{ij}\). Integrating the pointwise lower bound using the normalization of \(f_0\) and bounding the denominators in~\eqref{eq:chernoff} from below by \((1-s)^{N_\ell}\) and \(s^{N_\ell}\), respectively, we obtain, for every \(s\in(0,1)\),
\begin{equation}
\frac1{\max(R_+,R_-)}\le O_{ij}
\le(1-s)^{-n_+}s^{-n_-}R_+^{-s}R_-^{-(1-s)}.
\label{eq:19}
\end{equation}
The hypothesis labels \(i\) and \(j\) remain fixed across slots, and the same parameter \(s\) is used in every slot.

Let \(R_{\max}=\max(R_+,R_-)\) denote the dominant directional product. If \(R_+\ge R_-\), choosing \(1-s=(2+\Delta)^{-1}\) with \(\Delta=\log(R_+/R_-)\) gives \(R_+^{-s}R_-^{-(1-s)}\le e/R_+\), \((1-s)^{-n_+}=(2+\Delta)^{n_+}\), and \(s^{-n_-}\le2^{n_-}\). The case \(R_-\ge R_+\) follows by symmetry. Since \(\Delta\le\log R_{\max}\), \(2+\Delta\le2(1+\Delta)\), and \(n_++n_-\le N\), substituting the corresponding choice of \(s\) into~\eqref{eq:19} yields
\begin{equation}
\frac1{R_{\max}}\le O_{ij}
\le\min\left\{1,\frac{e\,2^N(1+\log R_{\max})^N}{R_{\max}}\right\}.
\label{eq:20}
\end{equation}
Up to a polylogarithmic factor, the larger directional product governs the conditional overlap. For fixed \(\mathbf g\), the BH choice \(s=1/2\) captures the arithmetic mean of the accumulated directional exponents, whereas the matching upper and lower bounds characterize the exact conditional overlap exponent.

For independent fading, we assume that each gain has a power-law lower tail in the sense that
\begin{equation}
\lim_{x\to0^{+}}\frac{F_\ell(x)}{\gamma_\ell x^{k_\ell}}=1,
\label{eq:21}
\end{equation}
where \(F_\ell(x)=\Pr(g_\ell\le x)\) represents the cumulative distribution function (CDF) of \(g_\ell\), \(\gamma_\ell>0\) is a fixed constant, and \(k_\ell>0\) is the lower tail exponent of the gain.
The following lemma gives the high-SNR orders needed to average the overlap bounds over fading.

\begin{lemma}[Averaging negative powers]\label{lem:negpower}
Let \(g\) be a gain whose CDF \(F\) satisfies~\eqref{eq:21} with lower tail exponent \(k>0\), and fix \(c>0\) and \(a>0\). Then, as \(\rho\to\infty\),
\begin{equation}
\mathbb E_{g}\bigl[(1+c\rho g)^{-a}\bigr]=
\begin{cases}
\Theta(\rho^{-a}),&a<k,\\
\Theta(\rho^{-k}\log\rho),&a=k,\\
\Theta(\rho^{-k}),&a>k,
\end{cases}
\label{eq:negpower}
\end{equation}
where the positive constants implicit in \(\Theta(\cdot)\) may depend on fixed parameters but not on \(\rho\).
\end{lemma}
\begin{proof}
See Appendix~\ref*{S-proof:negative-powers} in~\cite{Cui2026SupplementaryProofs}.
\end{proof}

The parameterization in~\cite{Wang2003Parameterization} relates high-SNR diversity and coding gains to the behavior of the SNR density near the origin. Lemma~\ref{lem:negpower} gives the asymptotic orders of the averages involving negative powers under the CDF condition~\eqref{eq:21}.

\begin{theorem}[Exact pairwise diversity]\label{thm:2}
If the gains are independent across slots and satisfy~\eqref{eq:21}, the exponent of \(\overline O_{ij}=\mathbb E_{\mathbf g}[O_{ij}(\mathbf g)]\) exists and equals
\begin{equation}
\begin{aligned}
d_{ij}
&=-\lim_{\rho\to\infty}\frac{\log\overline O_{ij}(\rho)}{\log\rho}\\
&=\max_{0\le s\le1}\Bigg[
\sum_{\ell\in\mathcal D_+}\min(k_\ell,sN_\ell)\\
&\qquad+\sum_{\ell\in\mathcal D_-}\min(k_\ell,(1-s)N_\ell)
\Bigg],
\end{aligned}
\label{eq:22}
\end{equation}
where \(s\in[0,1]\) is the Chernoff parameter, and \(\mathcal D_+=\mathcal S_j\setminus\mathcal S_i\) and \(\mathcal D_-=\mathcal S_i\setminus\mathcal S_j\) denote the directional support differences, i.e., the sets of slots that are active only in codeword \(j\) and only in codeword \(i\), respectively. The endpoint values in~\eqref{eq:22} follow by continuity of the exponent expression from \(0<s<1\). Equivalently,
\begin{equation}
\begin{aligned}
d_{ij}={}&\min_{\mathbf u\in[0,1]^{|\mathcal D|}}
\Bigg\{\sum_{\ell\in\mathcal D}k_\ell u_\ell\\
&+\max\Bigg[\sum_{\ell\in\mathcal D_+}N_\ell(1-u_\ell),
\sum_{\ell\in\mathcal D_-}N_\ell(1-u_\ell)\Bigg]\Bigg\},
\end{aligned}
\label{eq:23}
\end{equation}
where \(\mathcal D=\mathcal D_+\cup\mathcal D_-=\mathcal S_i\triangle\mathcal S_j\) is the symmetric difference of the two supports, and \(\mathbf u=(u_\ell)_{\ell\in\mathcal D}\) is the fade depth vector.
\end{theorem}
\begin{proof}
See Appendix~\ref*{S-proof:pairwise-diversity} in~\cite{Cui2026SupplementaryProofs}.
\end{proof}

For a fixed codebook, the received variance ratios of jointly active slots in \(\mathcal I_\pm\) are bounded by the corresponding ratios of positive transmit levels. These slots affect only the multiplicative constants in~\eqref{eq:19}, while the support difference \(\mathcal D\) determines the diversity exponent.

In~\eqref{eq:23}, the fade depth vector \(\mathbf u\) describes events on which \(g_\ell\) is of order \(\rho^{-u_\ell}\). The first term is the exponent of the probability of the fading event, and the second is the exponent of the conditional overlap. Minimizing their sum identifies the dominant error event, which may involve partial fades.

\begin{corollary}[Codebook diversity]\label{cor:codebook}
Under the assumptions of Theorem~\ref{thm:2}, the following holds:
\begin{equation}
\frac1M\max_{i<j}\overline O_{ij}
\le\overline P_s\le\frac1M\sum_{i<j}\overline O_{ij},
\label{eq:24}
\end{equation}
and
\begin{equation}
d_s=d_b=\min_{i<j}d_{ij}.
\label{eq:codebook-diversity}
\end{equation}
\end{corollary}
\begin{proof}
See Appendix~\ref*{S-proof:codebook-diversity} in~\cite{Cui2026SupplementaryProofs}.
\end{proof}

Corollary~\ref{cor:codebook} extends the pairwise exponents of Theorem~\ref{thm:2} to the entire codebook. The two bounds in~\eqref{eq:24} differ by at most a factor of \(M(M-1)/2\), which is independent of \(\rho\). Thus, the SEP and BEP have the same diversity order, determined by the weakest codeword pair. A codebook meets a target diversity order if and only if every codeword pair has at least that order.

To evaluate \(\min_{i<j}d_{ij}\) for the channel model in~\eqref{eq:3}, we derive the lower tail exponent of the normalized Rician gain. Polar integration of the complex Gaussian density yields
\begin{equation}
f_g(x)=(K+1)e^{-K-(K+1)x}
I_0\!\left(2\sqrt{K(K+1)x}\right),
\label{eq:25}
\end{equation}
where \(f_g\) represents the probability density function of the gain for \(x\ge0\) and \(I_0(\cdot)\) is the modified Bessel function of the first kind and order zero. Since \(f_g(0)=(K+1)e^{-K}>0\), the CDF satisfies \(F_g(x)=(K+1)e^{-K}x+O(x^2)\) as \(x\to0^{+}\), so every fixed finite \(K\) gives \(k_\ell=1\). The following corollary gives a sufficient condition on the sample counts for the diversity order to equal the support distance.

\begin{corollary}[Diversity from support distance]\label{cor:support}
Under independent Rician fading with a fixed finite \(K\), if every slot in each support difference \(\mathcal S_i\triangle\mathcal S_j\), \(i<j\), satisfies \(N_\ell\ge2\), then
\begin{equation}
d_s=d_b=\min_{i<j}d_{ij}=\min_{i<j}|\mathcal S_i\triangle\mathcal S_j|.
\label{eq:26}
\end{equation}
Equivalently, the pairwise diversity order is the Hamming distance between the binary activation patterns of the two codewords.
\end{corollary}
\begin{proof}
See Appendix~\ref*{S-proof:support-distance} in~\cite{Cui2026SupplementaryProofs}.
\end{proof}

Setting \(s=1/2\) in~\eqref{eq:22} makes every term associated with the support difference equal one. The condition \(N_\ell\ge2\) is sufficient for arbitrary directional patterns, whereas a specific codeword pair may require a weaker condition.

\begin{figure}[!t]
\centering
\includegraphics[width=\columnwidth]{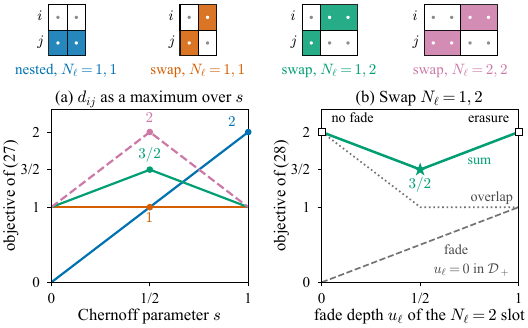}
\caption{Pairwise diversity under independent Rician fading. Top schematics show codewords \(i,j\) by rows and distinguishing slots by columns, with filled cells indicating activity and dots indicating complex samples. (a) Objective of~\eqref{eq:22}, with dots marking \(d_{ij}\). (b) Fade and overlap terms and their sum in~\eqref{eq:23} for the mixed swap, with \(u_\ell=0\) on \(\mathcal D_+\).}
\label{fig:diversity-exponent}
\vspace{-4mm}
\end{figure}

The equality \(d_{ij}=\sum_{\ell\in\mathcal D}k_\ell\) holds if and only if
\begin{equation}
\max_{\ell\in\mathcal D_+}\frac{k_\ell}{N_\ell}
+\max_{\ell\in\mathcal D_-}\frac{k_\ell}{N_\ell}\le1,
\label{eq:27}
\end{equation}
where the maximum over an empty set is defined as zero. All terms in the positive direction saturate precisely when \(s\ge\max_{\ell\in\mathcal D_+}k_\ell/N_\ell\), whereas those in the negative direction saturate when \(s\le1-\max_{\ell\in\mathcal D_-}k_\ell/N_\ell\). Under independent Rician fading with a fixed finite \(K\), nested supports have at most one nonempty directional support difference, so \(N_\ell\ge1\) suffices. If both directional sets are nonempty and each distinguishing slot contains one complex sample,~\eqref{eq:22} reduces to \(d_{ij}=\max(|\mathcal D_+|,|\mathcal D_-|)\). A two-slot swap has diversity order one. For the mixed swap with one slot in each direction, \(N_\ell=1\) on \(\mathcal D_+\) and \(N_\ell=2\) on \(\mathcal D_-\) give \(d_{ij}=\max_{s\in[0,1]}\{s+\min[1,2(1-s)]\}=3/2\). Fig.~\ref{fig:diversity-exponent} illustrates these cases for pairs with \(|\mathcal D|=2\) under Rician fading. In Fig.~\ref{fig:diversity-exponent}(a), the objective of~\eqref{eq:22} shows that the nested pair and the swap with two samples per slot attain diversity order two, the swap with one sample per slot has order one, and the mixed swap reaches \(3/2\) at \(s=1/2\). Fig.~\ref{fig:diversity-exponent}(b) decomposes the objective of~\eqref{eq:23} for the mixed swap into its fade and overlap terms. Their sum is minimized by a partial fade of depth \(1/2\) in the slot containing two samples, whereas the endpoints \(u_\ell=0,1\) both give an exponent of \(2\). Restricting the fade depths to zero or one would therefore miss the dominant error event.

The objective in~\eqref{eq:22} is continuous, concave, and piecewise linear. A maximizer can be found among \(s=0\), \(s=1\), and the breakpoints in \((0,1)\) of the form \(k_\ell/N_\ell\) for \(\ell\in\mathcal D_+\) or \(1-k_\ell/N_\ell\) for \(\ell\in\mathcal D_-\). Evaluating at most \(|\mathcal D|+2\) candidate points suffices for each pair. Thus, the theoretical diversity order of a fixed codebook is directly computable. Support structure can guide codebook initialization, while choosing positive levels at an operating SNR still requires a criterion for finite SNR. These theorems apply to a fixed codebook, whereas reoptimizing at each SNR yields a family \(\mathbf V(\rho)\) whose supports and level ratios may vary.

%% file: sections/04_codebook_design.tex
\section{Codebook Design for \texorpdfstring{$M$}{M}-VPNM}\label{sec:design}

This section presents the design of the variance codebook for a given SNR and channel distribution. Since the exact BEP depends on the complete decision regions, the proposed design minimizes the BH bound in~\eqref{eq:13} via a two-stage procedure. Specifically, Stage~I optimizes a repetition codebook to construct a pool of feasible seeds, whereas Stage~II refines vector codebooks from these seeds and selects the final codebook.
\subsection{Problem Formulation}\label{problem-formulation}

For a fixed SNR, channel distribution, \(M,L,N_\ell\), and bit labels, the codebook design problem can be formulated as
\begin{equation}
\min_{\mathbf V\in\mathcal C}\overline P_b(\mathbf V),
\label{eq:29}
\end{equation}
where \(\overline P_b(\mathbf V)\) is the average BEP in~\eqref{eq:9} for codebook \(\mathbf V\), and the feasible set of variance levels is defined as
\begin{equation}
\mathcal C=\left\{\mathbf V\in\mathbb R^{M\times L}\mid
0\le v_{m\ell}\le v_{\max},\ \langle\mathbf A,\mathbf V\rangle_F=1\right\},
\label{eq:feasible}
\end{equation}
where \(v_{\max}\ge1\) is the peak-to-average variance ratio, and \(\mathbf A=[a_{m\ell}]\in\mathbb R_{>0}^{M\times L}\) is the matrix of power weights with entries \(a_{m\ell}=N_\ell/(MN)\). The equality \(\langle\mathbf A,\mathbf V\rangle_F=1\) is equivalent to~\eqref{eq:2}. This constraint fixes the average power across equiprobable symbols while allowing different mean transmitted energies for individual codewords.

The set \(\mathcal C\) is compact and convex, and it is nonempty since \(\mathbf1_M\mathbf1_L^{\mathsf T}\) is a feasible point. If \(v_{\max}=1\), the average power equality forces every entry to equal one, precluding a distinguishable $M$-ary codebook. We therefore use \(v_{\max}>1\) to allow distinct codewords. Projection is performed onto \(\mathcal C\), and candidate codebooks are screened for compliance with the power constraints and to exclude coincident or numerically indistinguishable codewords.

Direct optimization of~\eqref{eq:29} is difficult since the decision regions depend on the codebook. Each objective evaluation must account for competition among candidate codewords and channel averaging, with accurate tail integration when error probabilities are small. Therefore, equation~\eqref{eq:29} specifies the ultimate performance metric, whereas the design uses the BH surrogate from~\eqref{eq:13}.
\subsection{Bhattacharyya Surrogate and Two-Stage Framework}\label{bhattacharyya-surrogate-and-two-stage-framework}

By following~\eqref{eq:13}, we replace the BEP in~\eqref{eq:29} by the BH surrogate:
\begin{equation}
J_{\mathrm{BH}}(\mathbf V)
=\frac1{MB}\sum_{1\le i<j\le M}H_{ij}\overline\beta_{ij}(\mathbf V),
\label{eq:30}
\end{equation}
where \(H_{ij}\) is the Hamming distance defined after~\eqref{eq:9}, and \(\overline\beta_{ij}(\mathbf V)\) is the average BH coefficient~\eqref{eq:14} evaluated for codebook \(\mathbf V\). The objective \(J_{\mathrm{BH}}\) is an upper bound on the average BEP. We optimize its untruncated form to preserve smoothness. Taking the logarithm preserves the minimizers of the strictly positive objective.

Using \(Q\)-point quadrature for the channel expectations in~\eqref{eq:14} yields the numerical design problem:
\begin{equation}
\min_{\mathbf V\in\mathcal C}\ \Phi_Q(\mathbf V)=\log J_Q(\mathbf V),
\label{eq:31}
\end{equation}
where \(\Phi_Q\) is the numerical design objective and \(J_Q(\mathbf V)=\sum_{i<j}H_{ij}\beta_{ij,Q}(\mathbf V)/(MB)\) is the quadrature BH surrogate. The quadrature approximation \(\beta_{ij,Q}\) of \(\overline\beta_{ij}\) is given by
\begin{equation}
\beta_{ij,Q}=
\prod_{\ell=1}^L\sum_{r=1}^Q\omega_{\ell r}B_{ij\ell}^{(r)},
\label{eq:betaQ}
\end{equation}
where \(r\in\{1,\ldots,Q\}\) indexes quadrature nodes, \(g_{\ell r}\ge0\) is the \(r\)th gain node of slot \(\ell\), \(\omega_{\ell r}>0\) is its normalized weight with \(\sum_{r=1}^Q\omega_{\ell r}=1\), and \(B_{ij\ell}^{(r)}=B_{ij\ell}(g_{\ell r})\) is the slot BH factor~\eqref{eq:slotBH} at that node. Accordingly, \(q_{m\ell}^{(r)}=1+\rho g_{\ell r}v_{m\ell}\) denotes the received variance at node \(r\). For an AWGN channel, setting \(Q=1\), \(g_{\ell1}=1\), and \(\omega_{\ell1}=1\) yields the exact BH coefficient.

The nodes, weights, and labels remain fixed throughout each local run. For independent slot gains, the product form in~\eqref{eq:betaQ} avoids explicitly constructing the \(Q^L\) joint quadrature nodes. The quadrature nodes and weights define a discrete gain distribution with tensor product structure, under which \(J_Q\) is a BH upper bound on the average BEP. For the continuous fading law, \(J_Q\) approximates \(J_{\mathrm{BH}}\), and the approximation accuracy can be improved by increasing the quadrature order.

For numerical stability, each slot factor is evaluated in the log domain as
\begin{equation}
\log B_{ij\ell}^{(r)}
=-N_\ell\log\cosh\!\left(
\frac{\log q_{i\ell}^{(r)}-\log q_{j\ell}^{(r)}}2\right).
\label{eq:32}
\end{equation}
Combining~\eqref{eq:32} with log-sum-exp evaluation of positive weighted sums avoids forming very small products before taking logarithms. Both stages use this objective family, with possibly different quadrature budgets. Stage~I optimizes \(M\) repetition levels and expands the resulting repetition codebook into diverse feasible seeds, whereas Stage~II refines these seeds through multi-start local updates of the \(ML\) vector entries and selects the final codebook using a common BH selection score.

\subsection{Repetition-Aided Initialization (Stage I)}\label{stage-i-repetition-aided-initialization}

Stage~I restricts the codebook to repetition form and solves
\begin{equation}
\min_{\mathbf v_{\mathrm{rep}}\in\mathcal A_{\mathrm{rep}}}
\Phi_{Q_{\mathrm{rep}}}(\mathbf v_{\mathrm{rep}}\mathbf1_L^{\mathsf T}),
\label{eq:33}
\end{equation}
where \(\mathbf v_{\mathrm{rep}}=(v_1,\ldots,v_M)^{\mathsf T}\in\mathbb R^M\) denotes the repetition level vector, \(Q_{\mathrm{rep}}\) is the quadrature order for repetition training, and the ordered repetition feasible set is defined as
\begin{equation}
\begin{aligned}
\mathcal A_{\mathrm{rep}}\!\!=\!\!\bigl\{
\mathbf v_{\mathrm{rep}}\!\!\in\!\![0,v_{\max}]^M\!\mid\!
\mathbf1_M^{\mathsf T}\mathbf v_{\mathrm{rep}}\!\!=\!\!M,\,
v_{m+1}\!-\!v_m\!\!\ge\!\delta\bigr\},
\end{aligned}
\label{eq:Arep}
\end{equation}
with the spacing constraint imposed for \(1\le m<M\). The minimum spacing \(\delta>0\) prevents numerical coincidence of the scalar levels. Repeating the same level in every slot reduces the weighted power constraint in~\eqref{eq:feasible} to the scalar mean equality \(\sum_{m=1}^M v_m / M=1\). The set \(\mathcal A_{\mathrm{rep}}\) is nonempty if and only if \((M-1)\delta/2\le1\le v_{\max}-(M-1)\delta/2\), as determined by the minimum and maximum attainable mean levels under the spacing and box constraints. In terms of the shifted levels \(v_m-(m-1)\delta\), the constraints specify a nondecreasing sequence, a common box constraint, and a fixed sum. The Euclidean projection onto \(\mathcal A_{\mathrm{rep}}\) therefore reduces to isotonic regression with box constraints, with a Lagrange multiplier enforcing the sum constraint.

Stage~I generates multiple ordered seeds, projects them onto \(\mathcal A_{\mathrm{rep}}\), and ranks them by their BH objective values. Selected seeds are optimized using a spectral projected gradient (SPG) method with analytical gradients, Barzilai-Borwein step sizes, and Armijo backtracking. The repetition gradient is obtained by summing the vector gradient along each row. All original seeds and valid endpoints are rescored using the same fine repetition quadrature. The valid candidate with the lowest numerical score, denoted by \(\widehat{\mathbf v}_{\mathrm{rep}}\), defines \(\widehat{\mathbf V}_{\mathrm{rep}}=\widehat{\mathbf v}_{\mathrm{rep}}\mathbf1_L^{\mathsf T}\in\mathcal C\).
The ordering constraint applies only to the scalar repetition levels in Stage~I, whereas Stage~II optimizes vector codebooks without column ordering constraints.

\begin{figure}[!t]
\centering
\includegraphics[width=\columnwidth]{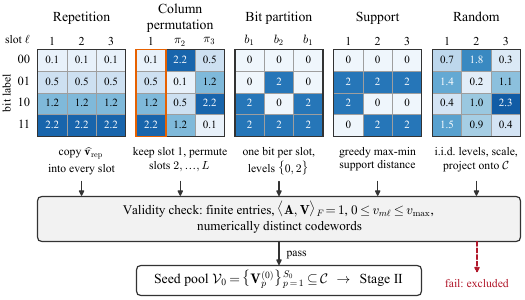}
\caption{Stage~I seed candidates for \(M=4\), \(L=3\), \(B=2\), equal \(N_\ell\), and \(v_{\max}=2.5\). Each panel is a candidate codebook with rows indexed by bit labels and columns by slots, shaded by the variance level. Every candidate has unit average power.}
\label{fig:seed-candidates}
\end{figure}

The output of Stage~I is a seed pool \(\mathcal V_0=\{\mathbf V_p^{(0)}\}_{p=1}^{S_0}\subseteq\mathcal C\) of \(S_0\ge1\) valid seeds that always contains \(\widehat{\mathbf V}_{\mathrm{rep}}\). For \(L=1\), it contains only the repetition result. For \(L>1\), it is augmented by the candidate families illustrated in Fig.~\ref{fig:seed-candidates}. The repetition candidate copies \(\widehat{\mathbf v}_{\mathrm{rep}}\) into every slot, and additional candidates permute the levels within all but one column. Candidates based on bit partitioning map the label bits to slots. Candidates based on support patterns, used when \(M\le2^L\), are constructed by greedily maximizing the minimum weighted support distance to the patterns already selected. Random candidates use independent nonnegative levels. All candidates are scaled to unit average power, projected onto \(\mathcal C\) when needed, and retained only if their codewords are numerically distinct.
\subsection{Multi-Start Vector Codebook Optimization (Stage II)}\label{stage-ii-multi-start-vector-codebook-optimization}

Starting from selected seeds in \(\mathcal V_0\), Stage~II uses SPG to update the full codebook as
\begin{equation}
\mathbf V^{(t+1)}=\mathbf V^{(t)}+\lambda_t\mathbf D^{(t)},
\label{eq:35}
\end{equation}
where \(t=0,1,\ldots\) is the iteration index, \(\lambda_t\in(0,1]\) is the backtracking factor, and \(\mathbf D^{(t)}\in\mathbb R^{M\times L}\) is the projected gradient direction defined by
\begin{equation}
\mathbf D^{(t)}
=\Pi_{\mathcal C}\!\left(\mathbf V^{(t)}-\eta_t\nabla \Phi_{Q_{\mathrm{vec}}}(\mathbf V^{(t)})\right)-\mathbf V^{(t)},
\label{eq:direction}
\end{equation}
where \(\Pi_{\mathcal C}\) denotes the Euclidean projection onto \(\mathcal C\) in the Frobenius norm, \(\eta_t>0\) is the spectral step length, and \(Q_{\mathrm{vec}}\) is the fixed quadrature order for vector training. Different seeds may yield different candidate codebooks, so the final selection uses a common BH score.

The partial derivative of the logarithm of the conditional BH factor for slot \(\ell\) is
\begin{equation}
\zeta_{ij\ell,i}^{(r)}
=\frac{\partial\log B_{ij\ell}^{(r)}}{\partial v_{i\ell}}
=N_\ell\rho g_{\ell r}
\left(\frac1{2q_{i\ell}^{(r)}}-
\frac1{q_{i\ell}^{(r)}+q_{j\ell}^{(r)}}\right).
\label{eq:36}
\end{equation}
The derivative with respect to \(v_{j\ell}\) follows by interchanging \(i\) and \(j\), and derivatives with respect to entries in other rows are zero. By the chain rule, the full gradient \(\nabla \Phi_Q(\mathbf V)\in\mathbb R^{M\times L}\) has entries
\begin{equation}
\begin{aligned}\relax
[\nabla \Phi_Q(\mathbf V)]_{m\ell}
={}&\sum_{j=m+1}^{M}\xi_{mj}
\sum_{r=1}^{Q}\nu_{mj\ell r}\zeta_{mj\ell,m}^{(r)}\\
&+\sum_{i=1}^{m-1}\xi_{im}
\sum_{r=1}^{Q}\nu_{im\ell r}\zeta_{im\ell,m}^{(r)},
\end{aligned}
\label{eq:gradient-full}
\end{equation}
where \(1\!\le\! m\!\le\! M\), \(1\!\le\!\ell\!\le\! L\), empty sums equal zero, and \(\xi_{ij}\) is the normalized pair weight for \(1\!\le \!i<j\!\le\! M\), defined by
\begin{equation}
\xi_{ij}=\frac{H_{ij}\beta_{ij,Q}(\mathbf V)}{MBJ_Q(\mathbf V)}>0.
\label{eq:gradient-pair-weight}
\end{equation}
These weights satisfy \(\sum_{i<j}\xi_{ij}=1\). The normalized quadrature weight is
\begin{equation}
\nu_{ij\ell r}=
\frac{\omega_{\ell r}B_{ij\ell}^{(r)}}
{\sum_{r'=1}^{Q}\omega_{\ell r'}B_{ij\ell}^{(r')}},
\label{eq:gradient-node-weight}
\end{equation}
where \(r,r'\in\{1,\ldots,Q\}\) index quadrature nodes. These weights satisfy \(\nu_{ij\ell r}>0\) and \(\sum_{r=1}^{Q}\nu_{ij\ell r}=1\).

The projection onto \(\mathcal C\) is given componentwise by
\begin{equation}
[\Pi_{\mathcal C}(\mathbf Z)]_{m\ell}
=\left[z_{m\ell}-\mu a_{m\ell}\right]_0^{v_{\max}},
\label{eq:37}
\end{equation}
where \(\mathbf Z=[z_{m\ell}]\in\mathbb R^{M\times L}\) is the matrix to be projected and \(\mu\in\mathbb R\) is the Lagrange multiplier for the power equality constraint. The multiplier is chosen to satisfy \(\psi(\mu)=1\), where \(\psi\) is the weighted power of the clipped matrix defined by
\begin{equation}
\psi(\mu)=\sum_{m=1}^M\sum_{\ell=1}^L
a_{m\ell}[z_{m\ell}-\mu a_{m\ell}]_0^{v_{\max}}.
\label{eq:psi}
\end{equation}
The representation in~\eqref{eq:37} follows from the Karush-Kuhn-Tucker conditions of the strictly convex projection problem, in which the power equality constraint couples the entries only through \(\mu\)~\cite{Boyd2004Convex}. Since \(\psi\) is continuous and nonincreasing in \(\mu\), the multiplier can be found by bisection. The multiplier may be nonunique if \(\psi(\mu)=1\) holds over an interval, but strict convexity ensures that the projected matrix is unique.

\begin{algorithm}[!t]
\small
\caption{Two-Stage Codebook Design Using the BH Objective for $M$-VPNM}\label{alg:design}
\KwIn{\(M,L,N_1,\ldots,N_L,\rho,v_{\max}\), channel statistics, fixed bit labels, spacing \(\delta\), reset safeguard \(\varepsilon_{\mathrm{reset}}\), quadrature rules \(Q_{\mathrm{rep}},Q_{\mathrm{vec}},Q_{\mathrm{sel}}\), and budgets for seeds, iterations, and backtracking.}
\KwOut{Codebook \(\widehat{\mathbf V}\).}
\StageComment{Repetition-aided initialization (Stage I)}
Generate ordered scalar seeds and project them onto \(\mathcal A_{\mathrm{rep}}\)\;
Select seeds with the lowest BH values for local optimization\;
\ForEach{selected scalar seed}{
  Minimize~\eqref{eq:33} using SPG\;
}
Rescore all seeds and endpoints with \(Q_{\mathrm{rep}}\) and set \(\widehat{\mathbf V}_{\mathrm{rep}}=\widehat{\mathbf v}_{\mathrm{rep}}\mathbf1_L^{\mathsf T}\)\;
\lIf{\(L=1\)}{\Return \(\widehat{\mathbf V}_{\mathrm{rep}}\)}
Add the structured and random vector candidates of Stage I\;
Retain feasible candidates with numerically distinct codewords to form \(\mathcal V_0\ni\widehat{\mathbf V}_{\mathrm{rep}}\)\;
\StageComment{Multi-start vector optimization (Stage II)}
\For{\(p=1,\ldots,S\)}{
  Initialize \(\mathbf V^{(0)}\) from a seed in \(\mathcal V_0\) and set \(\eta_0=\eta_{\mathrm{reset}}(\mathbf V^{(0)})\)\;
  \For{\(t=0,1,\ldots\) until~\eqref{eq:40} holds or the budget is exhausted}{
    Compute \(\mathbf D^{(t)}\) by~\eqref{eq:direction} and~\eqref{eq:37}\;
    \(\lambda_t\leftarrow1\)\;
    \lWhile{\eqref{eq:39} fails}{\(\lambda_t\leftarrow\vartheta\lambda_t\)}
    \(\mathbf V^{(t+1)}\leftarrow\mathbf V^{(t)}+\lambda_t\mathbf D^{(t)}\)\;
    Update \(\eta_{t+1}\) by~\eqref{eq:38}, or by \(\eta_{\mathrm{reset}}\) if the curvature test fails\;
  }
  Add a valid endpoint to \(\mathcal V_{\mathrm{opt}}\)\;
}
Rescore \(\mathcal V_{\mathrm{cand}}=\mathcal V_0\cup\mathcal V_{\mathrm{opt}}\) with \(Q_{\mathrm{sel}}\) and select \(\widehat{\mathbf V}\) by~\eqref{eq:42}\;
\end{algorithm}

The spectral step uses curvature information from successive iterates via the Barzilai-Borwein two-point construction~\cite{Barzilai1988TwoPoint}. When the positive curvature test passes, the next step length is
\begin{equation}
\eta_{t+1}=
\left[\frac{\langle\mathbf S^{(t)},\mathbf S^{(t)}\rangle_F}
{\langle\mathbf S^{(t)},\mathbf Y^{(t)}\rangle_F}\right]_{\eta_{\min}}^{\eta_{\max}},
\label{eq:38}
\end{equation}
where \(\mathbf S^{(t)}=\mathbf V^{(t+1)}-\mathbf V^{(t)}\) and \(\mathbf Y^{(t)}=\nabla \Phi_Q(\mathbf V^{(t+1)})-\nabla \Phi_Q(\mathbf V^{(t)})\) are the iterate and gradient differences, respectively. The lower and upper clipping bounds satisfy \(0<\eta_{\min}\le\eta_{\max}<\infty\). At initialization and whenever the curvature test fails, we use the reset step \(\eta_{\mathrm{reset}}(\mathbf V)=1/\max\{\|\nabla \Phi_Q(\mathbf V)\|_{\max},\varepsilon_{\mathrm{reset}}\}\), where \(\varepsilon_{\mathrm{reset}}>0\) is a fixed safeguard for the gradient scale. We combine SPG directions~\cite{Birgin2000Spectral} with a monotone Armijo line search.

Specifically, a trial step \(\lambda_t\) is accepted if
\begin{equation}
\begin{aligned}
&\Phi_Q(\mathbf V^{(t)}+\lambda_t\mathbf D^{(t)})\\
&\quad\le\Phi_Q(\mathbf V^{(t)})+
\sigma\lambda_t\langle\nabla\Phi_Q(\mathbf V^{(t)}),\mathbf D^{(t)}\rangle_F,
\end{aligned}
\label{eq:39}
\end{equation}
where \(\sigma\in(0,1)\) is the Armijo parameter. Backtracking starts at \(\lambda_t=1\) and multiplies the trial step by a fixed reduction factor \(\vartheta\in(0,1)\). The optimality condition for projection onto \(\mathcal C\) yields \(\langle\nabla \Phi_Q(\mathbf V^{(t)}),\mathbf D^{(t)}\rangle_F\le-\|\mathbf D^{(t)}\|_F^2/\eta_t\), so every nonzero projected direction is a strict descent direction. Each update is a convex combination of feasible points and therefore remains in \(\mathcal C\). With a fixed finite quadrature rule and positive weights, \(\Phi_Q\) is smooth on a neighborhood of \(\mathcal C\), and its gradient is Lipschitz on \(\mathcal C\).

\begin{proposition}[Stationarity of Stage II]\label{prop:ideal}
With fixed quadrature nodes, uniform spectral step bounds \(0<\underline\eta\le\eta_t\le\overline\eta<\infty\), and step sizes accepted by~\eqref{eq:39}, the objective values of the iterates in~\eqref{eq:35} converge monotonically, \(\sum_t\|\mathbf D^{(t)}\|_F^2<\infty\), and every accumulation point is first-order stationary for problem~\eqref{eq:31}.
\end{proposition}
\begin{proof}
See Appendix~\ref*{S-proof:stage-ii-stationarity} in~\cite{Cui2026SupplementaryProofs}.
\end{proof}

A local run terminates when the normalized projected gradient residual satisfies
\begin{equation}
\frac{\|\Pi_{\mathcal C}(\mathbf V-\nabla \Phi_Q(\mathbf V))-\mathbf V\|_F}{1+\|\mathbf V\|_F}\le\varepsilon_{\mathrm{pg}},
\label{eq:40}
\end{equation}
where the numerator is the unit-step projected gradient residual and \(\varepsilon_{\mathrm{pg}}>0\) is the projected gradient tolerance.

The final codebook is selected from all initial seeds and valid local endpoints. Let \(\mathcal V_{\mathrm{opt}}\) collect the valid endpoints of the \(S\) vector local searches, with \(S_{\mathrm{opt}}=|\mathcal V_{\mathrm{opt}}|\le S\), and let \(\mathcal V_{\mathrm{cand}}=\mathcal V_0\cup\mathcal V_{\mathrm{opt}}\) be the candidate set. All candidates are rescored using the same finer quadrature order \(Q_{\mathrm{sel}}\), nodes, and labels. The output is
\begin{equation}
\widehat{\mathbf V}=\begin{cases}
\mathbf V_*,&\displaystyle\frac{J_{Q_{\mathrm{sel}}}(\mathbf V_*)}
{J_{Q_{\mathrm{sel}}}(\widehat{\mathbf V}_{\mathrm{rep}})}<1-\epsilon_{\mathrm{sel}},\\
\widehat{\mathbf V}_{\mathrm{rep}},&\text{otherwise},
\end{cases}
\label{eq:42}
\end{equation}
where \(\mathbf V_*\in\arg\min_{\mathbf V\in\mathcal V_{\mathrm{cand}}}J_{Q_{\mathrm{sel}}}(\mathbf V)\) is the best candidate under the common selection quadrature, and \(\epsilon_{\mathrm{sel}}\in[0,1)\) is the required relative improvement in the selection score. Equivalently, the first case applies when \(\Phi_{Q_{\mathrm{sel}}}(\widehat{\mathbf V}_{\mathrm{rep}})-\Phi_{Q_{\mathrm{sel}}}(\mathbf V_*)>-\log(1-\epsilon_{\mathrm{sel}})\). The rule retains the repetition codebook when the relative score improvement does not exceed \(\epsilon_{\mathrm{sel}}\).

Let \(\widehat{\mathbf V}_{\mathrm{init}}\) denote the output of~\eqref{eq:42} applied only to \(\mathcal V_0\). Since \(\mathcal V_0\subseteq\mathcal V_{\mathrm{cand}}\) and this selection uses the same score, threshold, and repetition reference as the final output \(\widehat{\mathbf V}\), the selection scores satisfy
\begin{equation}
\Phi_{Q_{\mathrm{sel}}}(\widehat{\mathbf V})
\le \Phi_{Q_{\mathrm{sel}}}(\widehat{\mathbf V}_{\mathrm{init}})
\le \Phi_{Q_{\mathrm{sel}}}(\widehat{\mathbf V}_{\mathrm{rep}}).
\label{eq:43}
\end{equation}
If the best candidate in \(\mathcal V_0\) satisfies the threshold condition, the best candidate in \(\mathcal V_{\mathrm{cand}}\) also satisfies it and has no higher score. Otherwise, selection from \(\mathcal V_0\) returns the repetition reference, while selection from \(\mathcal V_{\mathrm{cand}}\) returns either that reference or a candidate with a lower score. Monotonicity of the logarithm then gives~\eqref{eq:43}.
Algorithm~\ref{alg:design} summarizes the complete two-stage procedure.
\vspace{-4mm}
\subsection{Computational Complexity}\label{overall-algorithm-and-computational-complexity}

Each evaluation of the BH objective and gradient has a computational complexity of \(\mathcal{O}(QM^2L)\) across all codeword pairs, slots, and quadrature nodes. Each Stage~II iteration incurs a cost of \(\mathcal{O}((1+n_{\mathrm{ls}})Q_{\mathrm{vec}}M^2L+B_\Pi ML)\), where \(n_{\mathrm{ls}}\) denotes the number of objective evaluations during the line search and \(B_\Pi\ge1\) represents the upper bound on the bisection steps per projection. The overall computational cost accumulates these costs per iteration over all starts and iterations, while incorporating \(\mathcal{O}(S(Q_{\mathrm{vec}}M^2L+B_\Pi ML))\) for initialization and \(\mathcal{O}((S_0+S_{\mathrm{opt}})Q_{\mathrm{sel}}M^2L)\) for final rescoring. Meanwhile, Stage~I requires \(\mathcal{O}(Q_{\mathrm{rep}}M^2L)\) per BH evaluation and \(\mathcal{O}(B_\Pi M)\) per scalar projection. Finally, checking one candidate for numerically indistinguishable codewords entails a complexity of \(\mathcal{O}(M^2L)\), whereas the optional support enumeration with incremental distance updates requires \(\mathcal{O}(M2^LL)\) and is thus restricted to small values of \(L\).

%% file: sections/05_numerical_results.tex
\begin{figure}[!t]
\centering
\subfloat[Codebooks\label{fig:fixed-support-codebooks}]{%
  \includegraphics[width=0.75\columnwidth]{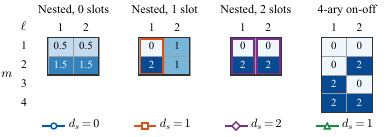}}\\[0mm]
\subfloat[SER\label{fig:fixed-support-ser}]{%
  \includegraphics[width=0.8\columnwidth]{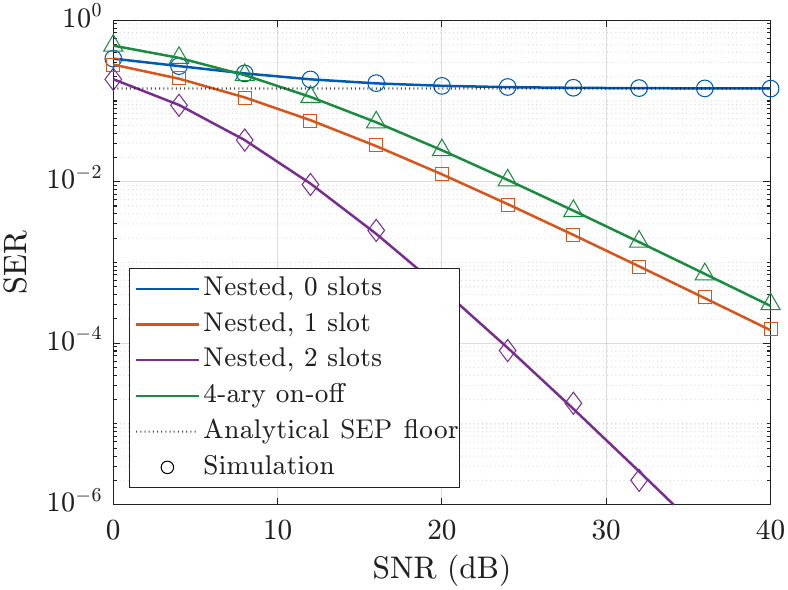}}
\caption{Fixed codebooks with different support patterns and their SER under independent Rayleigh fading, with \(L=2\) and \(N_1=N_2=2\). (a) Normalized levels \(v_{m\ell}\), with framed slots forming the support difference of each binary pair and \(d_s\) given by~\eqref{eq:26}. (b) SER versus SNR.}
\label{fig:fixed-support-patterns}
\vspace{-4mm}
\end{figure}

\section{Numerical Results}\label{sec:results}
In this section, we validate the error analysis and evaluate the proposed codebook design using numerical integration and Monte Carlo simulations. All experiments use equal slot lengths \(N_\ell=N/L\), noise variance normalized to unity, and ML detection~\eqref{eq:6} with known channel power gains.
\subsection{Error Floors and Diversity Mechanisms}\label{error-floors-and-diversity-mechanisms}

We first evaluate fixed normalized codebooks over an SNR sweep under independent Rayleigh fading with \(L=2\) slots of two complex samples each, giving \(N=4\).
Fig.~\ref{fig:fixed-support-codebooks} shows the four codebooks.
The three binary configurations, labeled ``Nested, 0 slots,'' ``Nested, 1 slot,'' and ``Nested, 2 slots,'' have the respective row sets \(\{(0.5,0.5),(1.5,1.5)\}\), \(\{(0,1),(2,1)\}\), and \(\{(0,0),(2,2)\}\).
The number in each binary label counts the slots in the support difference, which are framed in Fig.~\ref{fig:fixed-support-codebooks}, with zero indicating identical supports.
The four-ary on-off codebook has rows \((0,0)\), \((0,2)\), \((2,0)\), and \((2,2)\).
Each resulting matrix \(\mathbf V\in\mathbb R_{\ge0}^{M\times2}\) satisfies~\eqref{eq:2}, and the binary and four-ary configurations carry one and two bits per frame, respectively.
The bottom row of Fig.~\ref{fig:fixed-support-codebooks} lists each codebook's minimum support distance, which equals its SEP diversity order \(d_s\) by~\eqref{eq:26}.

Fig.~\ref{fig:fixed-support-ser} shows the numerically integrated SEPs (solid curves) and the symbol error rates (SERs) from
waveform Monte Carlo simulations (markers).
The binary codebook with repeated supports approaches the positive SEP floor predicted by Theorem~\ref{thm:1}, indicated by the dotted line computed from~\eqref{eq:16}.
This floor arises because the corresponding finite-sample Gamma energy distributions retain overlap even as receiver noise becomes negligible.
The other three codebooks have distinct codeword supports, and their SEPs continue to decrease as the SNR increases.

%
Equation~\eqref{eq:26} gives diversity orders one and two for the one-slot and two-slot nested pairs, respectively, consistent with the steeper decay of the latter in Fig.~\ref{fig:fixed-support-ser}. The four-ary codebook has \(d_s=1\), so its weakest pairs give first-order diversity despite the four distinct supports. The simulation markers follow the integrated curves at moderate error probabilities.

\begin{figure}[!t]
\centering
\subfloat[BER\label{fig:fixed-samples-ber}]{%
  \includegraphics[width=0.49\columnwidth]{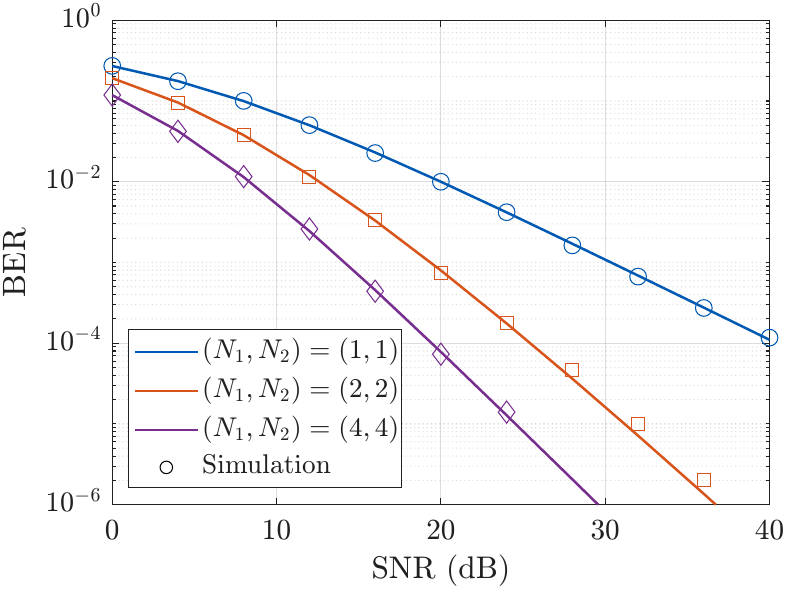}}\hfill
\subfloat[Effective diversity\label{fig:fixed-samples-exponent}]{%
  \includegraphics[width=0.49\columnwidth]{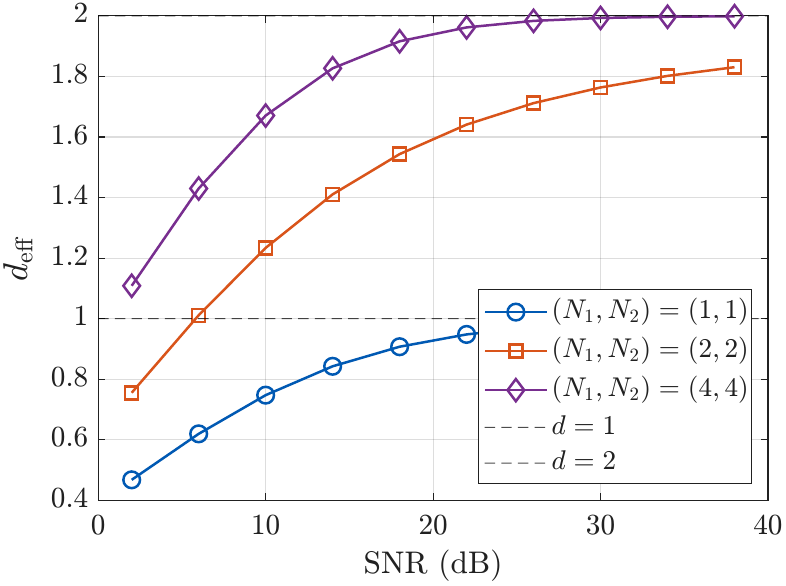}}
\caption{Effects of the sample count for the fixed binary codebook with rows \((0,2)\) and \((2,0)\) under independent Rayleigh fading. (a) BER versus SNR, with integrated curves and simulation markers. (b) Effective diversity from~\eqref{eq:effective-diversity}. The allocations \((1,1)\), \((2,2)\), and \((4,4)\) use \(N=2,4,8\) samples, respectively. 
}
\label{fig:fixed-sample-diversity}
\vspace{-4mm}
\end{figure}

In Fig.~\ref{fig:fixed-sample-diversity}, we use the fixed binary codebook with rows \((0,2)\) and \((2,0)\) to examine the sample condition in~\eqref{eq:22}.
The sample allocations \((N_1,N_2)=(1,1)\), \((2,2)\), and \((4,4)\) give total sample counts \(N=2,4,8\), respectively.
Since \(\rho\) is the SNR per sample, these configurations have normalized average frame energies \(N\rho\) and information rates \(1/N\) bits per complex sample.
The local decay exponent is computed from the numerically integrated BEP as
\begin{equation}
d_{\mathrm{eff},k}=
-\frac{\log\overline P_b(\rho_{k+1})-\log\overline P_b(\rho_k)}
{\log\rho_{k+1}-\log\rho_k},
\label{eq:effective-diversity}
\end{equation}
where \(k=1,\ldots,R-1\) indexes adjacent points of the increasing \(R\)-point grid of SNR values on a linear scale. Each resulting exponent is plotted at the midpoint between the two corresponding SNR values in dB.

For this codebook with equal sample counts per slot, setting \(s=1/2\) in~\eqref{eq:22} attains the upper bound \(\min(N_1,2)\), giving \(d_b=1,2,2\) for the three allocations.
Fig.~\ref{fig:fixed-samples-exponent} shows the effective exponents approaching their predicted limits of one or two.
Over the displayed SNR range, the effective diversity exponent for the \((4,4)\) allocation approaches two more rapidly than that for the \((2,2)\) allocation.
Fig.~\ref{fig:fixed-samples-ber} also shows that increasing the sample count from two to four per slot improves the BEP at finite SNR, although the asymptotic diversity order remains two.
Together, these results show how the sample count affects the diversity order and the BEP at finite SNR, with the diversity order saturating at two for this codebook.

\begin{figure}[!t]
\centering
\includegraphics[width=0.8\columnwidth]{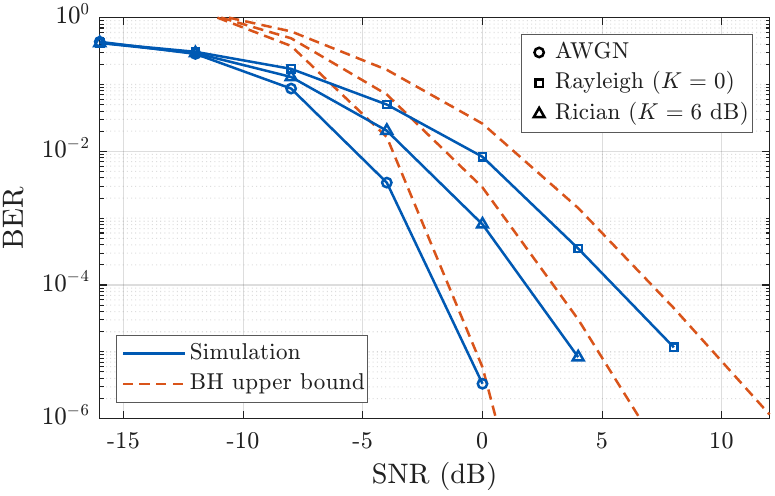}
\caption{Monte Carlo BER and the BH upper bound on the BEP versus SNR for \(M=8\) and \(N=120\). 
}
\label{fig:ber-bh-m8}
\vspace{-4mm}
\end{figure}

Fig.~\ref{fig:ber-bh-m8} compares the Monte Carlo BER estimates with the BH upper bound weighted by Hamming distances in~\eqref{eq:13} for \(M=8\) and \(N=120\) over AWGN, Rayleigh, and Rician channels.
The bound lies above the simulated BER at all plotted SNRs.
The untruncated BH sum exceeds one at low SNR.
As the SNR increases, the gap shrinks in AWGN, while in the two fading channels the bound decays with nearly the same slope as the simulated BER.
The bound also preserves the BER ordering of the three channels.
These results support the use of the BH upper bound as a surrogate objective for codebook design.

\begin{figure*}[!t]
\centering
\subfloat[\(M=8\), \(L=6\)\label{fig:ber-snr-m8l6}]{%
  \includegraphics[width=0.328\textwidth]{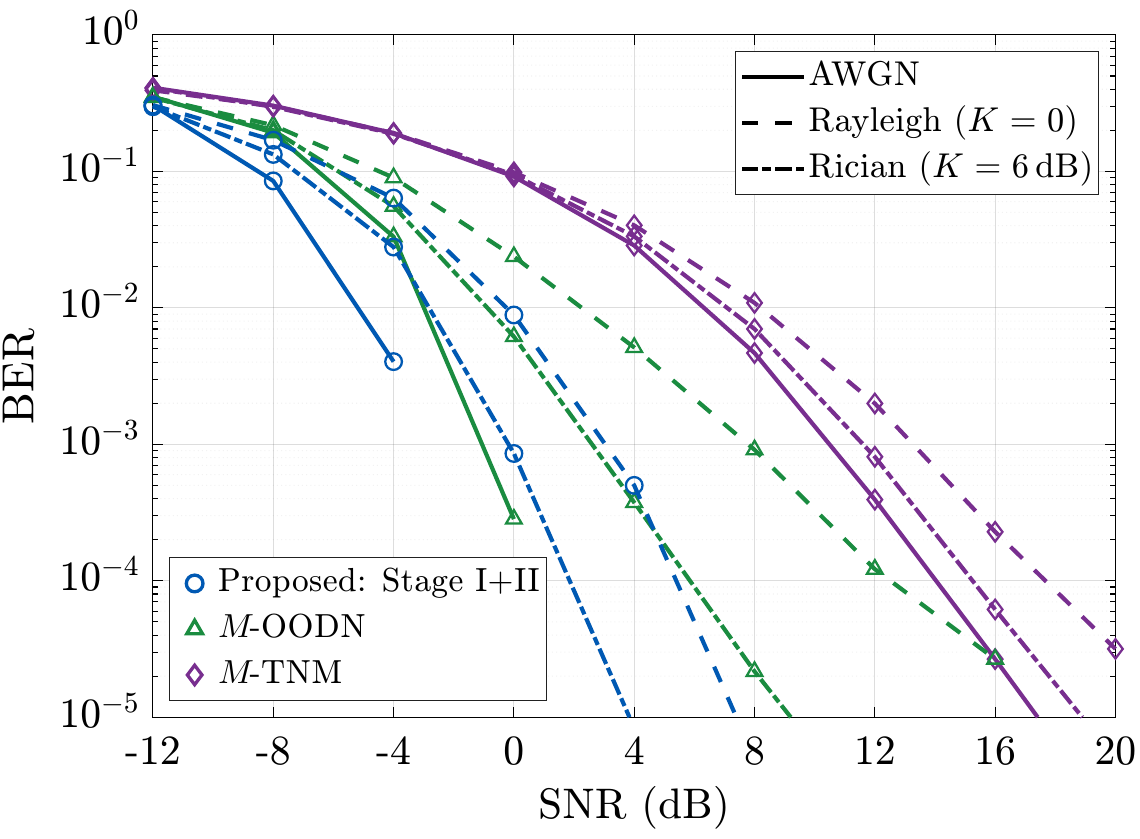}}\hfill
\subfloat[\(M=8\), \(L=12\)\label{fig:ber-snr-m8l12}]{%
  \includegraphics[width=0.328\textwidth]{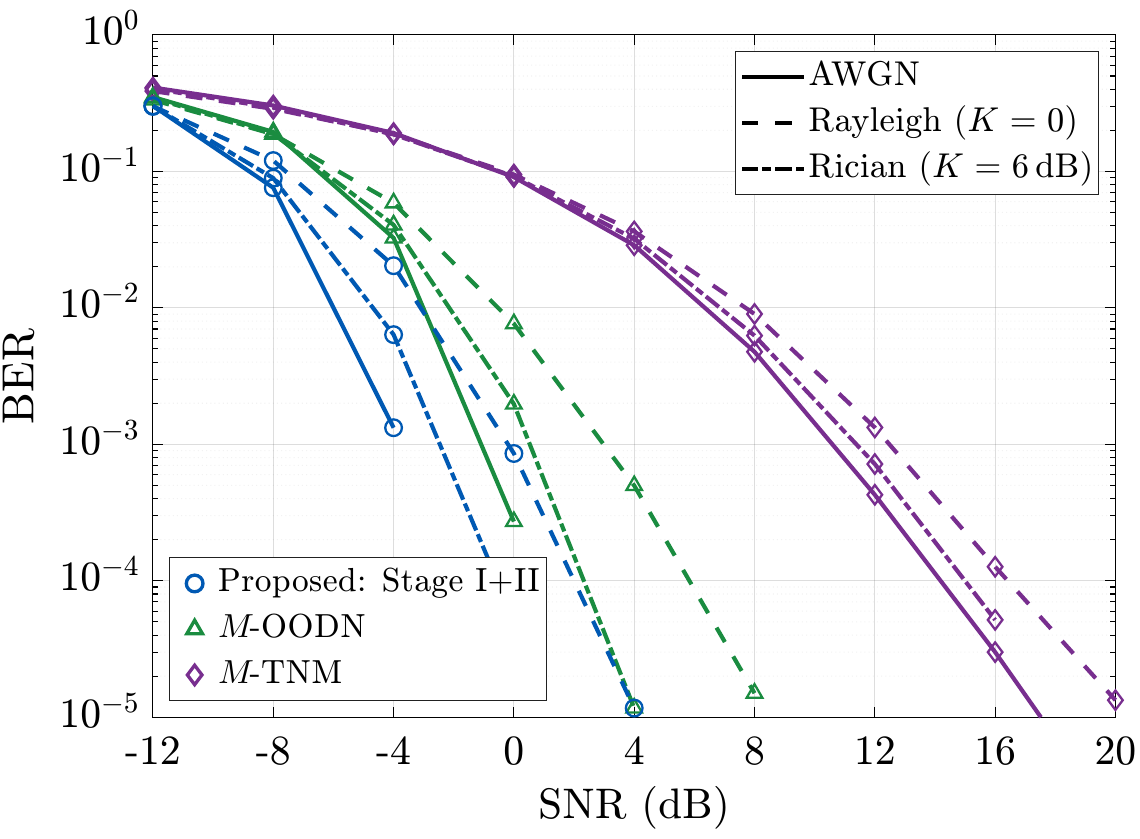}}\hfill
\subfloat[\(M=16\), \(L=12\)\label{fig:ber-snr-m16l12}]{%
  \includegraphics[width=0.328\textwidth]{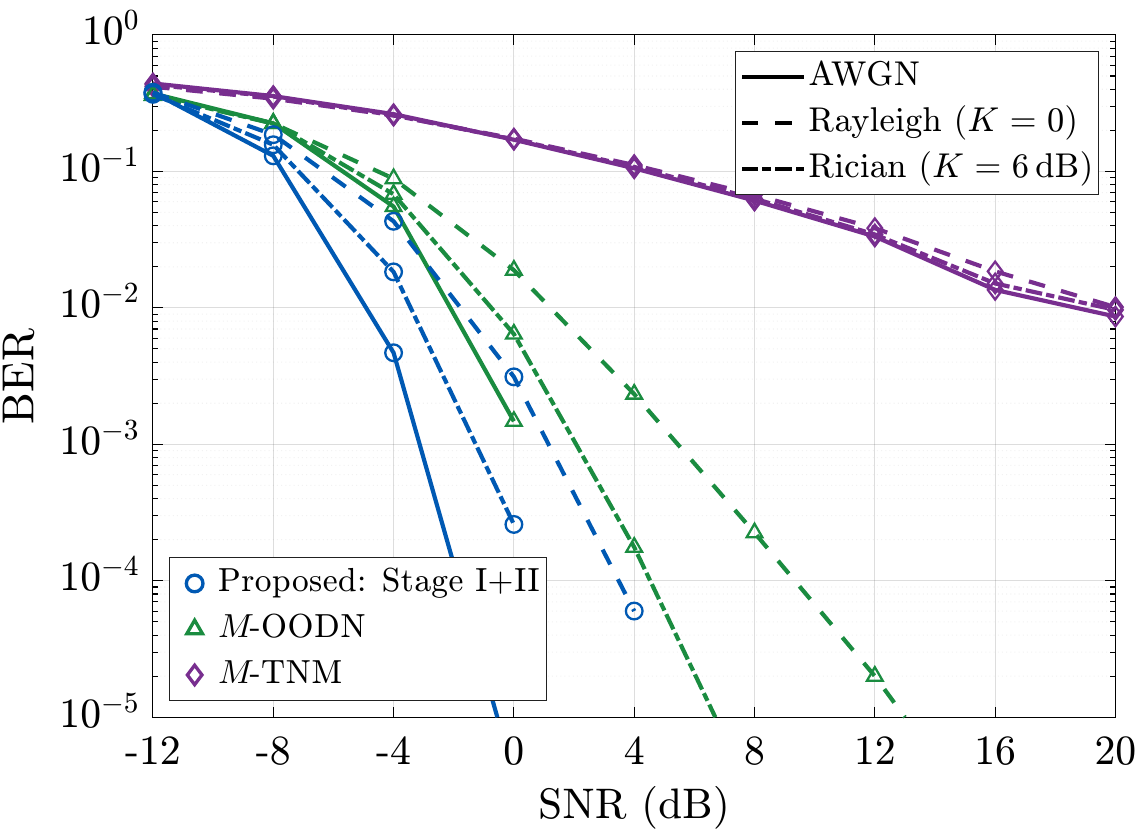}}
\caption{Simulated BER versus SNR with \(N=120\) under AWGN, Rayleigh, and Rician channels.
}
\label{fig:ber-snr-comparison}
\vspace{-4mm}
\end{figure*}
\vspace{-4mm}
\subsection{BER Evaluation of Optimized Codebooks}\label{simulation-setup-and-analytical-validation}

\begin{figure*}[!t]
\centering
\subfloat[\(M=8\), \(L=6\)\label{fig:ber-nb-m8l6}]{%
  \includegraphics[width=0.328\textwidth]{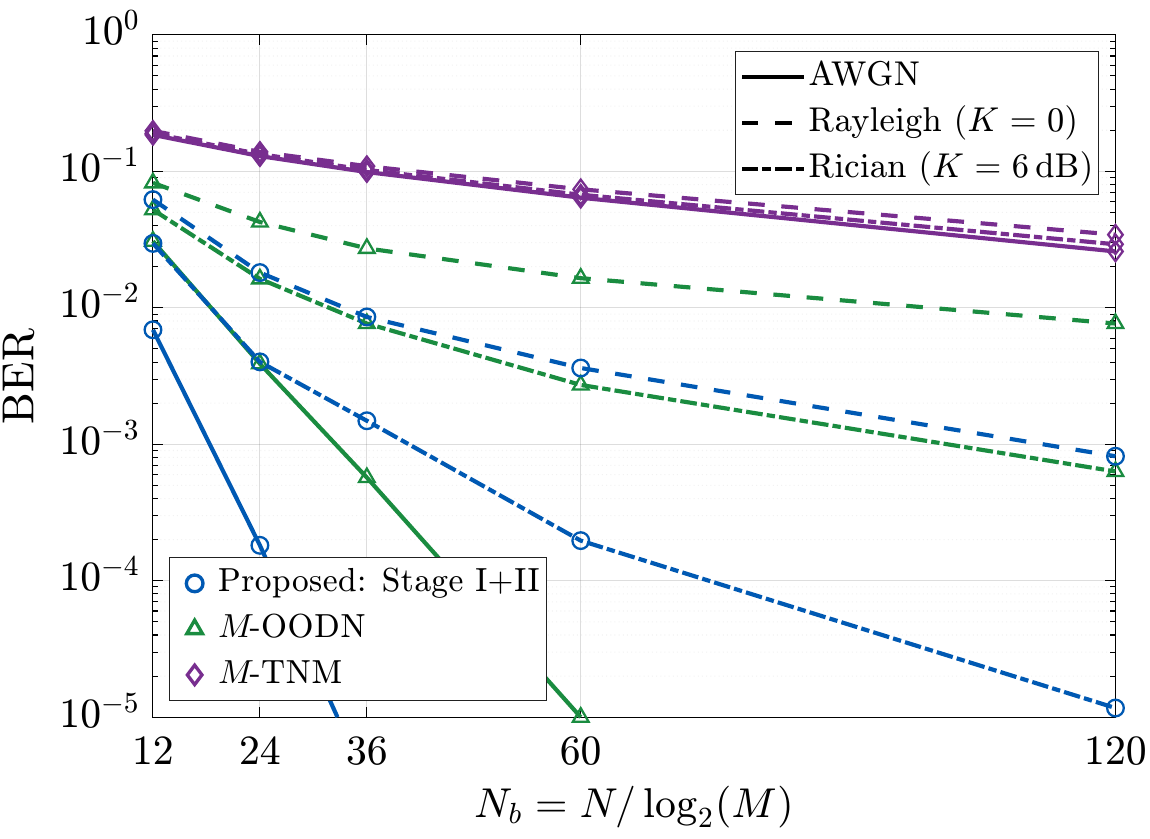}}\hfill
\subfloat[\(M=8\), \(L=12\)\label{fig:ber-nb-m8l12}]{%
  \includegraphics[width=0.328\textwidth]{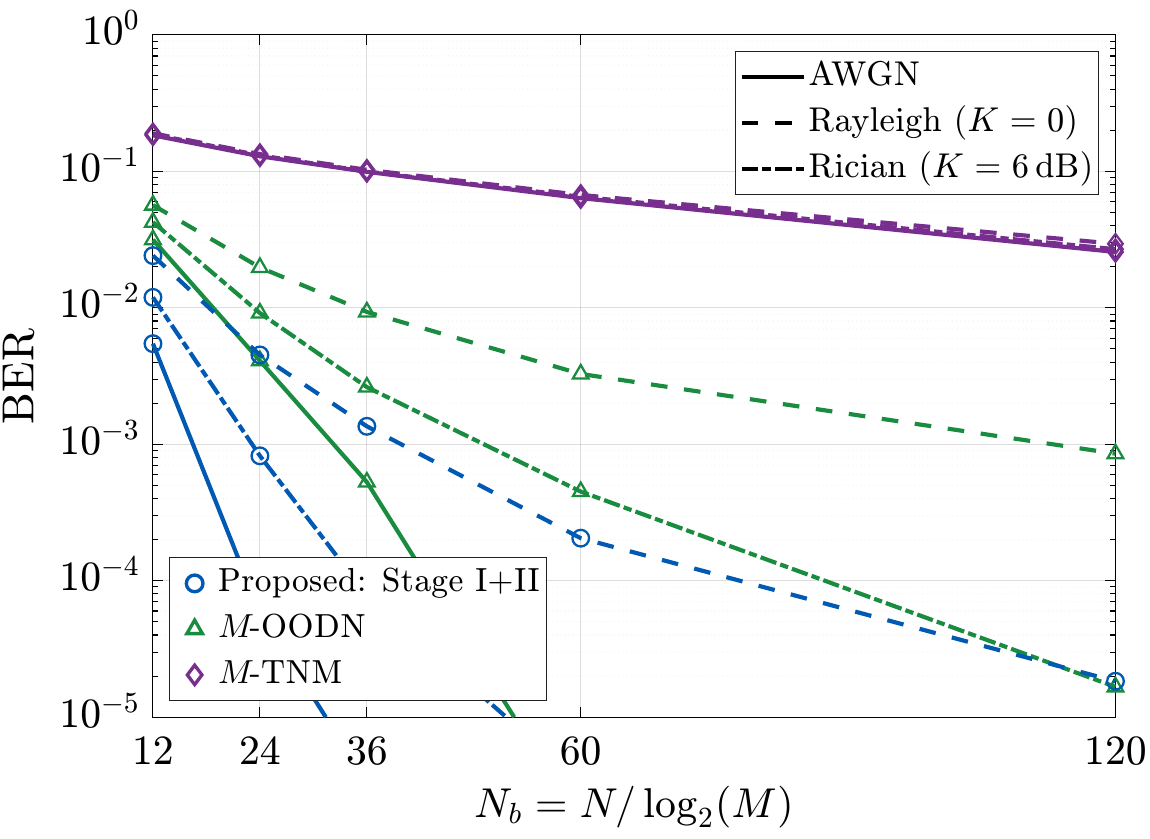}}\hfill
\subfloat[\(M=16\), \(L=12\)\label{fig:ber-nb-m16l12}]{%
  \includegraphics[width=0.328\textwidth]{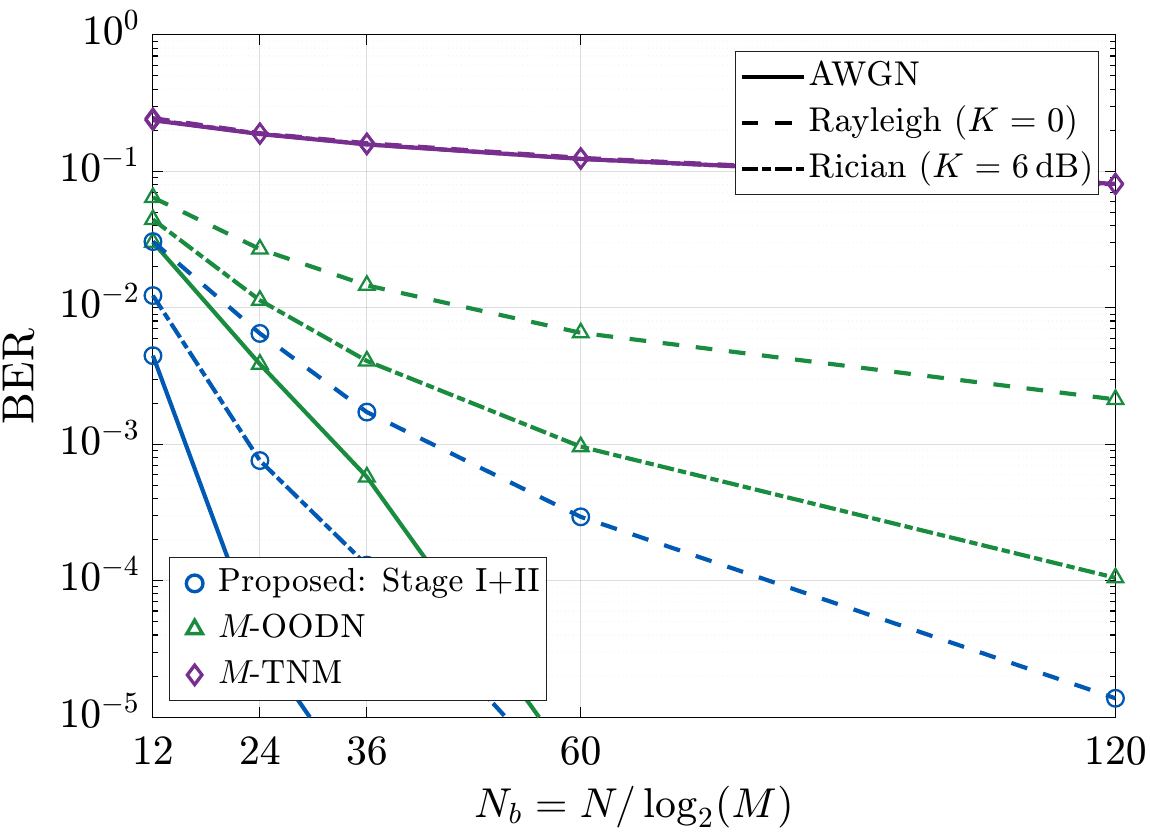}}
\caption{Simulated BER versus \(N_b=N/\log_2 M\) at \(0\) dB SNR under AWGN, Rayleigh, and Rician channels. 
}
\label{fig:ber-nb-comparison}
\vspace{-6mm}
\end{figure*}

We next compare the optimized codebooks with two baselines under a common setup.
The proposed $M$-VPNM scheme uses the codebook returned by Algorithm~\ref{alg:design}.
$M$-TNM is the scalar $M$-ary thermal noise modulation scheme of~\cite{Alshawaqfeh2026Mary}, which maintains a single variance level across each frame. Its variance levels are locally optimized to minimize the BEP under the same constraints.
$M$-OODN is the multi-bit on-off scheme of~\cite{dosAnjos2026MultiBit}, which assigns each bit to its own group of \(I\) contiguous slots with levels \(0\) and \(2\).
In Figs.~\ref{fig:ber-snr-comparison} and~\ref{fig:ber-nb-comparison}, each scheme carries \(B\) bits per frame over \(L=BI\) slots of equal length under the configurations \((M,L)=(8,6)\), \((8,12)\), and \((16,12)\), corresponding to \(I=2\), \(4\), and \(3\), respectively.
All codebooks satisfy the average power constraint~\eqref{eq:2} and the peak constraint with \(v_{\max}=5\).
All schemes use fixed bit labels.
The codebooks for the proposed scheme and $M$-TNM are obtained separately for each channel and each combination of \(M\), \(L\), \(N\), and SNR. $M$-OODN uses the fixed construction described above.
For the proposed codebook design scheme, we set \(\varepsilon_{\mathrm{reset}}=0.1\) in the Stage~II reset rule for all experiments.

Fig.~\ref{fig:ber-snr-comparison} shows the Monte Carlo BER versus SNR for \(N=120\).
In Fig.~\ref{fig:ber-snr-comparison}, the proposed $M$-VPNM scheme attains the lowest BER across all evaluated channels and configurations, except at the lowest SNR point for \(M=16\). All schemes still have high BERs at this point.
At a given BER, the proposed scheme requires a lower SNR than $M$-OODN, with the largest SNR gain under Rayleigh fading.
The gain over $M$-TNM is even larger. 

The support structures of the benchmark codebooks help explain these performance differences.
The advantage over $M$-OODN under Rayleigh fading reflects the limited diversity order of $M$-OODN.
$M$-OODN uses a fixed codebook in which two codewords differing in one bit differ in all \(I\) slots assigned to that bit, so its minimum support distance is \(I\).
With \(N_\ell\ge10\) samples per slot,~\eqref{eq:26} gives $M$-OODN a diversity order \(I\) under independent Rayleigh fading, consistent with the smallest observed advantage for \((8,12)\), which has the largest \(I\).
For \((8,6)\), the BER of $M$-OODN under Rayleigh fading decreases more slowly than that of the proposed $M$-VPNM scheme over the plotted high-SNR range.
$M$-TNM degrades most as \(M\) grows.
A scalar alphabet admits at most two supports, so several $M$-TNM codewords share the full support at every SNR when \(M\ge4\).
For \(M=16\), its BER at high SNR decreases only slowly in the three channels, consistent with the overlap mechanism identified by Theorem~\ref{thm:1} for fixed codebooks with repeated supports.

With \(N=120\) and \(L=12\) fixed, we compare the alphabet sizes \(M=8\) and \(M=16\) using the same number of samples per slot.
Doubling \(M\) from \(8\) to \(16\) increases the BER of the proposed $M$-VPNM scheme only moderately, and the SNR required to achieve a given low BER changes little.
With \(M=8\) and \(N=120\) fixed, increasing \(L\) from \(6\) to \(12\) reduces the number of samples per slot from \(20\) to \(10\).
In all three channels, the finer partition lowers the BER of the proposed $M$-VPNM scheme, and the improvement is most pronounced under fading.
Additional slots allow the optimizer to distribute variance differences across more coordinates and, under independent fading across slots, more channel gains.
The product in~\eqref{eq:14} captures the tradeoff between fewer observations per slot and the separation achieved by the optimized support and variance level patterns.
In these experiments with \(N=120\), the improved separation outweighs the loss of observations per slot.
Under fading, $M$-OODN follows the same trend because its minimum support distance doubles from two to four, whereas the BER of $M$-TNM changes much less.

Fig.~\ref{fig:ber-nb-comparison} shows the BER versus the number of samples per bit \(N_b\) at an SNR of \(0\) dB.
At a given \(N_b\) in Fig.~\ref{fig:ber-nb-comparison}, the frame length is \(N=N_b\log_2M\), and each slot contains \(N_\ell=N_b/I\) samples.
All configurations therefore share the same information rate \(1/N_b\) bits per complex sample and the same average energy per bit at the fixed SNR.
In every configuration and channel, the proposed $M$-VPNM scheme attains the lowest BER at every simulated \(N_b\), and its BER curves become more widely separated from those of $M$-OODN on the logarithmic scale as \(N_b\) grows.

Specifically, the BER of $M$-TNM decays most slowly in all cases and remains far above those of the other two schemes.
$M$-OODN allocates \(N_b\) samples to each bit, split equally among \(I\) slots with the same variance, and its likelihood in~\eqref{eq:5} factorizes over bits.
Its theoretical AWGN BEP therefore depends only on \(N_b\) and the SNR and is identical across the three configurations. The Monte Carlo curves nearly coincide in Fig.~\ref{fig:ber-nb-m8l6}, Fig.~\ref{fig:ber-nb-m8l12}, and Fig.~\ref{fig:ber-nb-m16l12}.
Under independent fading across slots, each bit experiences \(I\) independent channel gains. In the evaluated configurations, $M$-OODN has a lower BER for larger \(I\), consistent with its greater diversity order. Its BER nevertheless remains well above that of the proposed $M$-VPNM scheme at large \(N_b\).
For \(M=8\), the finer partition with \(L=12\) markedly lowers the BER of the proposed $M$-VPNM scheme under fading, consistent with the trend at \(N=120\) in Fig.~\ref{fig:ber-snr-m8l6} and Fig.~\ref{fig:ber-snr-m8l12}.
With \(L=12\) and \(N_b\) fixed, increasing \(M\) from \(8\) to \(16\) increases the frame length from \(3N_b\) to \(4N_b\). At the same information rate and average energy per bit, the proposed $M$-VPNM scheme maintains a nearly unchanged BER, whereas the BER of $M$-OODN under fading increases as \(I\) decreases from \(4\) to \(3\). The advantage over $M$-OODN under fading is therefore larger for \(M=16\).

\begin{figure}[!t]
\centering
\includegraphics[width=0.8\columnwidth]{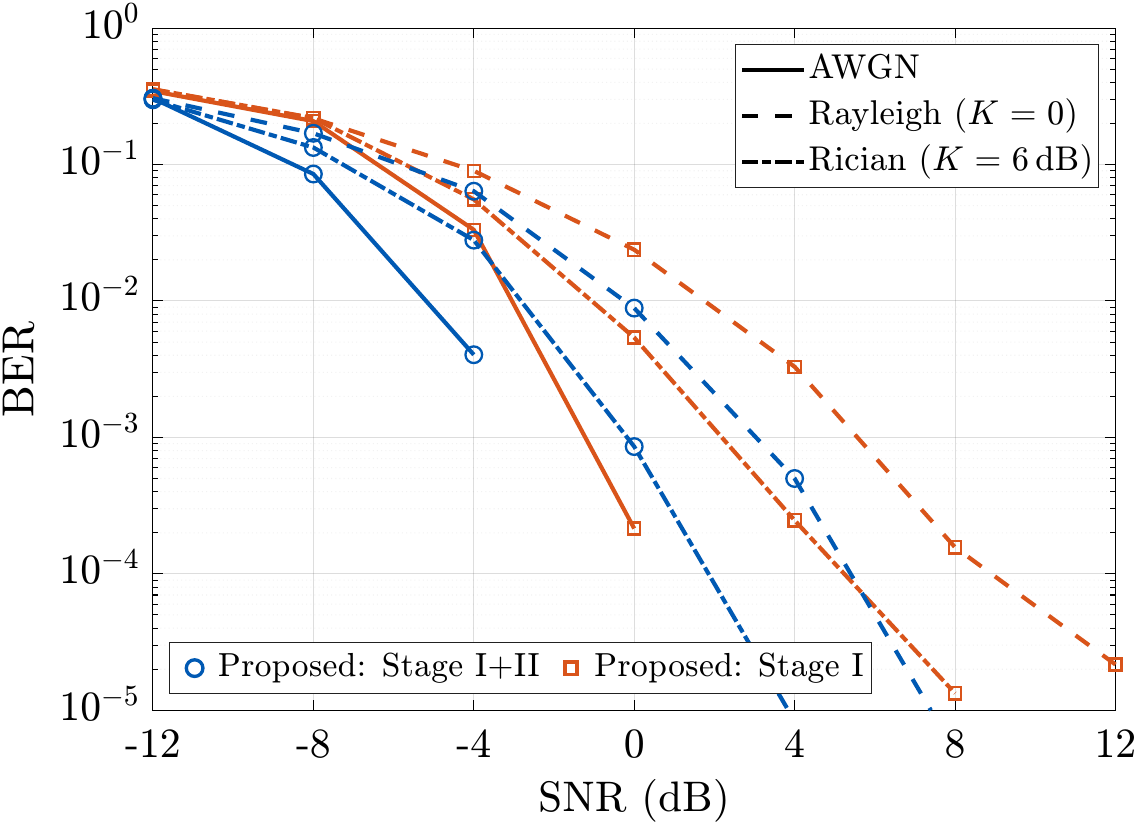}
\caption{Ablation of the proposed design for \((M,L)=(8,6)\) and \(N=120\). Stage~I+II denotes the complete design in Algorithm~\ref{alg:design}, and Stage~I denotes the design without vector refinement.}
\label{fig:stage-ablation}
\vspace{-6mm}
\end{figure}

In Fig.~\ref{fig:stage-ablation}, we conduct an ablation study to isolate the performance contribution of Stage~II for \((M,L)=(8,6)\). Specifically, we compare the complete two-stage design against Stage~I alone, represented by \(\widehat{\mathbf V}_{\mathrm{init}}\) in~\eqref{eq:43}, which employs the same seed pool, selection score, and threshold but omits the vector refinement step. 
Across all three channels, the Stage~I+II curves lie below the Stage~I curves at every displayed SNR point with observed errors, and the gap grows from low to moderate SNR.
The complete design thus reaches a given low BER at a lower SNR than Stage~I alone.
Note that~\eqref{eq:43} guarantees a nonincreasing selection score. In these experiments, the simulated BER follows the same ordering, confirming that the surrogate improvement achieved in Stage~II translates into actual error performance gains.

%% file: sections/06_conclusion.tex
\section{Conclusion}\label{sec:conclusion}

In this paper, we have developed an $M$-VPNM scheme with joint ML detection and BH codebook design under fixed sample and power budgets.
Our analysis establishes the necessary and sufficient support condition for vanishing SEP at high SNR and characterizes the pairwise and codebook diversity orders.
BH optimization jointly designs support patterns and positive variance levels.
These results guide the design of reliable noise modulation systems with limited sampling and power resources.
Future work will investigate noncoherent $M$-VPNM without requiring knowledge of instantaneous channel power gains and extend the framework to jointly exploit additional statistical features, including means, correlations, and higher-order moments.
\vspace{-4mm}